\documentclass[a4paper,11pt]{article}

\usepackage[T1]{fontenc}
\usepackage[utf8]{inputenc}
\usepackage{lmodern}
\usepackage{jheppub}       
\usepackage{mathtools}
\usepackage{amsthm}
\usepackage{microtype}
\usepackage{booktabs}
\usepackage{enumitem}
\usepackage{xcolor}
\usepackage{tikz}
\usepackage[normalem]{ulem} 
\usetikzlibrary{arrows.meta,calc}
\usepackage[font=small,labelfont=bf,labelsep=period]{caption}
\usepackage{subcaption}
\usepackage[skip=6pt plus 2pt, indent=0pt]{parskip}
\usepackage{cleveref}      

\definecolor{linkblue}{RGB}{28,69,135}
\definecolor{egvcolor}{RGB}{15,118,110}
\definecolor{ktcolor}{RGB}{126,58,150}
\definecolor{todocolor}{RGB}{176,48,36}

\hypersetup{
	linkcolor=linkblue, citecolor=linkblue, urlcolor=linkblue,
	pdftitle={Spontaneous symmetry breaking constraints from non-invertible symmetries},
	pdfauthor={Eduardo García-Valdecasas, Katarina Trailović}
}
\setlist{itemsep=2pt,topsep=4pt}

\crefformat{equation}{eq.~(#2#1#3)}
\Crefformat{equation}{Eq.~(#2#1#3)}
\crefrangeformat{equation}{eqs.~(#3#1#4)--(#5#2#6)}
\crefmultiformat{equation}{eqs.~(#2#1#3)}{ and~(#2#1#3)}{, (#2#1#3)}{ and~(#2#1#3)}
\crefname{section}{section}{sections}        \Crefname{section}{Section}{Sections}
\crefname{appendix}{appendix}{appendices}    \Crefname{appendix}{Appendix}{Appendices}
\crefname{figure}{figure}{figures}           \Crefname{figure}{Figure}{Figures}
\crefname{table}{table}{tables}              \Crefname{table}{Table}{Tables}

\newcommand{\ZZ}{\mathbb{Z}}

\newcommand{\cC}{\mathcal{C}}

\newcommand{\cO}{\mathcal{O}}
\newcommand{\cT}{\mathcal{T}}

\newcommand{\vev}[1]{\langle #1\rangle}

\newcommand{\Tt}{\widetilde{T}}

\providecommand{\Z}{\mathbb Z}
\providecommand{\one}{\mathbf 1}
\providecommand{\IR}{\mathrm{IR}}
\providecommand{\CFTIR}{\mathrm{CFT}_{\mathrm{IR}}}
\providecommand{\cO}{\mathcal O}

\theoremstyle{plain}
\newtheorem{statement}{Statement}
\crefname{statement}{statement}{statements}
\Crefname{statement}{Statement}{Statements}

\theoremstyle{plain}            
\newtheorem{theorem}{Theorem}[section]
\newtheorem{proposition}[theorem]{Proposition}
\newtheorem{lemma}[theorem]{Lemma}

\theoremstyle{definition}       
\newtheorem{definition}[theorem]{Definition}

\theoremstyle{remark}           

\title{\boldmath Constraints on spontaneous symmetry breaking patterns with non-invertible symmetries}

\author[a,b,c]{Eduardo Garc\'ia-Valdecasas}
\author[d,e]{and Katarina Trailovi\'c}

\affiliation[a]{Department of Applied Physics, ETSIAE, Universidad Polit\'ecnica de Madrid,\\
	Plaza Cardenal Cisneros 3, 28040 Madrid, Spain}
\affiliation[b]{SISSA, Via Bonomea 265, Trieste 34136, Italy}
\affiliation[c]{INFN -- Sezione di Trieste, Via Valerio 2, 34127 Trieste, Italy}
\affiliation[d]{Jo\v{z}ef Stefan Institute, Jamova cesta 39, 1000 Ljubljana, Slovenia}
\affiliation[e]{Faculty of Mathematics and Physics, University of Ljubljana,\\
	Jadranska ulica 19, 1000 Ljubljana, Slovenia}

\emailAdd{eduardo.garcia-valdecasas@upm.es}
\emailAdd{katarina.trailovic@ijs.si}

\abstract{We study dynamical constraints in quantum field theories with a class of non-invertible symmetries that we dub \textit{tether} symmetries. The class is large, and is defined by a non-invertible defect that attaches a topological operator of an invertible symmetry to the operators charged under it. We derive constraints that the spontaneous breaking of the invertible symmetry places on that of the non-invertible one, in gapped vacua for the whole class and in gapless vacua for the non-invertible chiral symmetry of theories with an ABJ anomaly. In broad strokes, if the invertible symmetry is spontaneously broken, so is the non-invertible one.}

\begin{document}
	\maketitle
	\flushbottom
	
\section{Introduction and summary} \label{sec:intro}

The long-distance physics of a quantum field theory can rarely be computed directly. Along the renormalization group (RG) flow, couplings run, particles bind, and the infrared degrees of freedom may bear little resemblance to those of the ultraviolet. Symmetries are a notable exception: they are preserved along the flow, together with their 't~Hooft anomalies~\cite{tHooft:1979rat}, and the infrared theory has to realize them. This requirement strongly constrains the dynamics. If a continuous symmetry is spontaneously broken, the spectrum contains massless Goldstone bosons~\cite{Nambu:1960tm,Goldstone:1961eq,Goldstone:1962es}. If a symmetry has an 't~Hooft anomaly, the vacuum cannot be trivially gapped. In two dimensions, a continuous symmetry cannot be spontaneously broken at all~\cite{Mermin:1966fe,Coleman:1973ci}. None of these statements depends on the Lagrangian or on the strength of the coupling. They follow from the symmetry alone, and the behavior they describe is therefore universal.

Over the last decade the list of symmetries has grown considerably. In the modern view a symmetry is a topological operator~\cite{Gaiotto:2014kfa}, and this definition does not require the operator to have codimension one, or to have an inverse. Topological operators of higher codimension generate higher-form symmetries, which act on extended operators~\cite{Gaiotto:2014kfa}. Symmetries of different degrees can mix into higher groups~\cite{Kapustin:2013uxa,Cordova:2018cvg,Benini:2018reh}. Operators whose fusion is not that of a group generate non-invertible symmetries, long known in two dimensions~\cite{Frohlich:2004ef,Bhardwaj:2017xup,Chang:2018iay} and more recently found in higher ones~\cite{Heidenreich:2021xpr,Choi:2021kmx,Kaidi:2021xfk,Roumpedakis:2022aik,Bhardwaj:2022yxj,Choi:2022zal,Choi:2022jqy,Cordova:2022ieu}. The literature is too large to be reviewed here, and we refer the reader to~\cite{McGreevy:2022oyu,Cordova:2022ruw,Schafer-Nameki:2023jdn,Brennan:2023mmt,Bhardwaj:2023kri,Shao:2023gho,Costa:2024wks}. For our purposes the important fact is that generalized symmetries are also preserved along RG flows, and therefore constrain them. 

Generalized symmetries can have a richer structure than ordinary symmetries, which allows for new kinds of constraints. A first kind concerns \textit{explicit breaking}. In a four-dimensional $U(1)$ gauge theory, a chiral symmetry with an Adler--Bell--Jackiw (ABJ) anomaly is still a symmetry, although a non-invertible one~\cite{Choi:2022jqy,Cordova:2022ieu}. If the magnetic one-form symmetry of the gauge field is broken by dynamical monopoles, the chiral symmetry is broken as well, but only by exponentially small effects~\cite{Cordova:2022ieu}. Similarly, in higher groups and their non-invertible analogs, the energy scales at which the different symmetries can emerge are ordered~\cite{Cordova:2018cvg,Brennan:2020ehu,Choi:2022jqy,Cordova:2022ieu,Choi:2022fgx}.

A second kind of constraint concerns \textit{spontaneous breaking}, and is the subject of this paper. The prototype is the continuous abelian 2-group of~\cite{Cordova:2018cvg}, in which a zero-form symmetry $U(1)^{(0)}_A$ mixes with a one-form symmetry $U(1)^{(1)}_B$. There, the one-form symmetry cannot be spontaneously broken alone. Whenever $U(1)^{(1)}_B$ is spontaneously broken, so is $U(1)^{(0)}_A$. The Goldstone boson of a one-form symmetry is a photon~\cite{Gaiotto:2014kfa,Hofman:2018lfz,Lake:2018dqm}, so in a theory with this symmetry the photon never comes alone. It is accompanied by a Goldstone scalar, whatever the microscopic dynamics (see~\cite{Berean-Dutcher:2025ohp} for the corresponding soft theorems).

In this paper we explore constraints of the second kind that involve non-invertible symmetries, in which the spontaneous breaking patterns are restricted. In particular, the breaking of an invertible symmetry implies that of a non-invertible one. Non-invertible symmetries are known to constrain the infrared. They can be incompatible with a trivially gapped vacuum, in two dimensions~\cite{Chang:2018iay,Thorngren:2019iar,Komargodski:2020mxz,Zhang:2023wlu}, in four~\cite{Choi:2021kmx,Choi:2022zal,Apte:2022xtu,Kaidi:2023maf,Cordova:2023bja,Antinucci:2023ezl} and on the lattice~\cite{Levin:2019ifu,Seiberg:2024gek}, much like the anomalies of invertible symmetries~\cite{Cordova:2019bsd}. Their spontaneous breaking has also been studied. There is a Goldstone theorem for the non-invertible chiral symmetry~\cite{GarciaEtxebarria:2022jky}. The vacua and their order parameters have been studied in~\cite{Damia:2023gtc,Bhardwaj:2023idu,Bhardwaj:2023fca,Damia:2023ses,DelZotto:2025yoy}, the effective theories of the broken phase have been obtained from the symmetry TFT in~\cite{Antinucci:2024bcm,Arbalestrier:2025poq,Bonetti:2025dvm}, and soft theorems have been derived for axion-Maxwell theory in~\cite{Berean-Dutcher:2026alg,Brennan:2026agt}. Here we consider non-invertible symmetries whose action involves the topological operators of an invertible symmetry, in a sense made precise below, and derive the constraints on their realization in the vacua where the invertible symmetry is spontaneously broken.

\paragraph{Tether symmetries.} We consider a class of zero-form non-invertible symmetries that we call \emph{tether symmetries}, defined in \cref{sec:setup} by three ingredients: an invertible symmetry $G$ with topological operators $V$, a genuine operator $T$ that may be charged under $V$, and a non-invertible topological defect $D$ of codimension one that attaches $V$ to $T$. An operator $T$ that crosses $D$ does not come out free, but tethered: it sits on the boundary of an open $V$, see \cref{fig:attach}. The oldest example is the Kramers--Wannier line of the critical Ising model, which maps the spin to the disorder operator at the end of a $\ZZ_2$ line. The duality defects of four-dimensional theories~\cite{Choi:2021kmx,Kaidi:2021xfk} and the non-invertible chiral symmetry~\cite{Choi:2022jqy,Cordova:2022ieu} are of the same kind, with $V$ the operator of a one-form symmetry and $T$ a line.

\paragraph{Gapped vacua.} In \cref{sec:gapped} we consider a theory with a tether symmetry in a gapped vacuum and show three statements about the realization of the symmetry. We denote by $\Tt(\gamma)\,V(\Sigma)$, with $\partial\Sigma=\gamma$, the tethered operator to which $D$ maps $T(\gamma)$.
\begin{enumerate}
	\item If $D$ is not spontaneously broken and $T$ has an expectation value, then $V$ is not spontaneously broken. This holds whether or not $T$ is charged under $V$.
	\item If $T$ is charged under $V$ and either $T(\gamma)$ or $\Tt(\gamma)\,V(\Sigma)$ has an expectation value, then $D$ is spontaneously broken. Equivalently, in a gapped vacuum invariant under $D$, neither a charged $T$ nor its tethered image has an expectation value.
	\item If $D$ attaches a non-trivial element of $G$ to every genuine operator charged under $G$, then $D$ is spontaneously broken in every gapped vacuum where $G$ is completely broken.
\end{enumerate}
The first statement restricts the vacua that are invariant under $D$, and the other two give conditions under which $D$ is necessarily broken. We illustrate them in the tricritical Ising model, for duality defects, where we recover the condition of~\cite{Apte:2022xtu} for a gapped vacuum invariant under the defect, and in the vacua of the $\mathcal{N}=1^*$ theory~\cite{Damia:2023ses}.

\paragraph{Gapless vacua.} Without a gap the argument above does not apply. In \cref{sec:gapless} we show that the conclusion nevertheless holds for ABJ-like symmetries, namely those with the structure of the non-invertible chiral symmetry. Consider a four-dimensional theory with a magnetic one-form symmetry $U(1)^{(1)}_m$ and an axial current with an ABJ anomaly of coefficient $K$, as in \cref{eq:abj}. Let $D_u$, with $u\in\mathbb{Q}$, be the defect that implements a chiral rotation by $2\pi u/K$, which is non-invertible unless $u$ is an integer. Assuming that the deep infrared is a unitary conformal field theory, we prove two statements.
\begin{enumerate}
	\item The spontaneous breaking of the magnetic symmetry implies that of the non-invertible defects,
	\begin{equation}\label{eq:intro-top}
		U(1)^{(1)}_m\ \text{broken to}\ \ZZ_k\qquad\Longrightarrow\qquad D_u\ \text{broken for every}\ uk^2\notin\ZZ\,,
	\end{equation}
	where $k$ is the smallest magnetic charge of an 't~Hooft line with a perimeter law, see \cref{def:Zk}. In particular, if $U(1)^{(1)}_m$ is completely broken, $k=1$, every non-invertible $D_u$ is spontaneously broken.
	\item If $U(1)^{(1)}_m$ is spontaneously broken to $\ZZ_k$, the infrared necessarily contains a Goldstone boson of the chiral symmetry, $\vartheta\sim\vartheta+2\pi$, coupled to the field strength $f$ of the photon as
	\begin{equation}\label{eq:intro-axion}
		S_\IR\supset\frac{\ell}{8\pi^2}\int\vartheta\,f\wedge f\,,\qquad \ell\,q=Kk^2\,,\qquad \ell\in\ZZ\,,
	\end{equation}
	where $\ZZ_q$ is the subgroup of the chiral rotations that remains unbroken. Every $D_u$ with $uk^2/\ell\notin\ZZ$ is then spontaneously broken, which includes all those of the first statement.
\end{enumerate}
We give two proofs of the first statement. The first, in \cref{subsec:top-ops}, uses only the defects and the infrared coupling of the photon. The second, in \cref{subsec:current}, adapts the current algebra proof of~\cite{Cordova:2018cvg} for the abelian 2-group to the ABJ anomaly, and also gives the second statement. In short, with an ABJ anomaly the photon of a spontaneously broken $U(1)^{(1)}_m$ never comes alone. Its companion is an axion, and the coupling between the two is fixed by the anomaly.

\paragraph{Outline.} In \cref{sec:setup} we define tether symmetries and review the diagnostics of spontaneous symmetry breaking that we use. In \cref{sec:gapped} we study gapped vacua. In \cref{sec:gapless} we turn to gapless vacua, where we give the two proofs of \cref{eq:intro-top}, with the 2-group of~\cite{Cordova:2018cvg} as a warm-up. \Cref{sec:examples} contains the examples, and we close in \cref{sec:outlook} with an outlook. \Cref{app:flux} contains an alternative proof of \cref{eq:intro-top}, based on Ward identities on $S^2\times S^2$.
	
\section{Setup}
\label{sec:setup}

In this work we focus on the spontaneous breaking of a large class of zero-form non-invertible symmetries that we dub \textit{tether symmetries}. In this section we introduce them and review some properties of vacua with spontaneously broken symmetries that will come in handy later. 

\subsection{Tether symmetries}
\label{subsec:tether_sym}

Tether symmetries have three ingredients. First, an invertible topological  operator $V$, representing an element of a compact group $G$. Second, a genuine operator $T$ that may be charged under $V$,
\begin{equation}\label{eq:V-charge}
	V(S)\,T(\gamma)=\lambda\,T(\gamma)\,,
\end{equation}
when the sphere $S$ links $\gamma$ once. The operator $T$ is charged under $V$ if $\lambda \neq 1$. Third, a non-invertible topological defect $D$ of codimension one that \textit{attaches $V$ to $T$}, when a bubble of $D$ is swept across $T(\gamma)$, the operator comes out on the boundary of an open $V$,
\begin{equation}\label{eq:D-attach}
	T(\gamma)\;\longmapsto\;\Tt(\gamma)\,V(\Sigma)\,,\qquad \partial\Sigma=\gamma\,,
\end{equation}
where $\Tt$ is the operator that sits on the edge. In other words, $D$ maps the genuine operator $T(\gamma)$ to the non-genuine operator $\Tt(\gamma)\,V(\Sigma)$. The dimensions are then fixed: if $T$ has dimension $p$, the symmetry operator $V$ that measures its charge has dimension $d-p-1$, while $V(\Sigma)$ with $\partial\Sigma=\gamma$ has dimension $p+1$, hence $d=2p+2$. In four dimensions $T$ is a line and $V$ is the surface operator of a one-form symmetry, in two dimensions $T$ is a local operator and $V$ is a line.

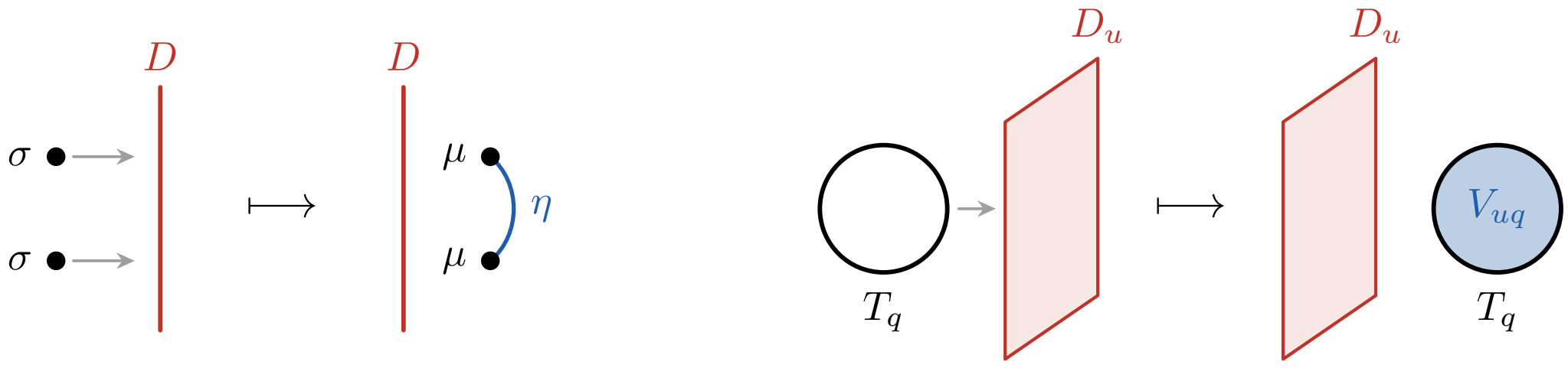
\begin{figure}[t]
	\centering
	\definecolor{Dcol}{RGB}{190,52,42}   
	\definecolor{Vcol}{RGB}{33,94,170}   
	\tikzset{
		defect/.style={Dcol, line width=1.1pt},
		sheet/.style={draw=Dcol, line width=0.8pt, fill=Dcol!12, line join=round},
		vline/.style={Vcol, line width=1pt},
		vsurf/.style={fill=Vcol, fill opacity=0.3},
		charged/.style={black, line width=1.1pt},
		move/.style={gray!75, line width=0.7pt, -{Stealth[length=4.5pt,width=4pt]}},
		pt/.style={circle, fill=black, inner sep=0pt, minimum size=4.6pt},
		lab/.style={font=\small},
	}
	\begin{subfigure}[b]{0.44\textwidth}
		\centering
		\begin{tikzpicture}[line cap=round]
			\path (0,-1.45) (0,1.6); 
			\draw[defect] (0,-1.05) -- (0,1.05) node[above, lab, text=Dcol] {$D$};
			\node[pt] (sy) at (-0.9,0.45) {};
			\node[pt] (sx) at (-0.9,-0.45) {};
			\node[lab, left=2pt] at (sy) {$\sigma$};
			\node[lab, left=2pt] at (sx) {$\sigma$};
			\draw[move] (-0.75,0.45) -- (-0.22,0.45);
			\draw[move] (-0.75,-0.45) -- (-0.22,-0.45);
			\node at (1.05,0) {$\longmapsto$};
			\begin{scope}[xshift=2.1cm]
				\draw[defect] (0,-1.05) -- (0,1.05) node[above, lab, text=Dcol] {$D$};
				\coordinate (my) at (0.75,0.45);
				\coordinate (mx) at (0.75,-0.45);
				\draw[vline] (my) to[bend left=50] node[right, lab, text=Vcol] {$\eta$} (mx);
				\node[pt] at (my) {};
				\node[pt] at (mx) {};
				\node[lab, left=2pt] at (my) {$\mu$};
				\node[lab, left=2pt] at (mx) {$\mu$};
			\end{scope}
		\end{tikzpicture}
		\caption{Ising model ($p=0$)}
		\label{fig:attach-ising}
	\end{subfigure}
	\hfill
	\begin{subfigure}[b]{0.52\textwidth}
		\centering
		\begin{tikzpicture}[line cap=round]
			\path (0,-1.45) (0,1.6); 
			\draw[sheet] (-0.4,-1.3) -- (0.4,-0.75) -- (0.4,1.3) -- (-0.4,0.75) -- cycle;
			\node[lab, text=Dcol, above] at (0.4,1.3) {$D_u$};
			\draw[charged] (-1.45,0) circle [radius=0.55];
			\node[lab, below=1pt] at (-1.45,-0.55) {$T_q$};
			\draw[move] (-0.8,0) -- (-0.48,0);
			\node at (1.2,0) {$\longmapsto$};
			\begin{scope}[xshift=2.4cm]
				\draw[sheet] (-0.4,-1.3) -- (0.4,-0.75) -- (0.4,1.3) -- (-0.4,0.75) -- cycle;
				\node[lab, text=Dcol, above] at (0.4,1.3) {$D_u$};
				\fill[vsurf] (1.45,0) circle [radius=0.55];
				\draw[charged] (1.45,0) circle [radius=0.55];
				\node[lab, text=Vcol] at (1.45,0) {$V_{uq}$};
				\node[lab, below=1pt] at (1.45,-0.55) {$T_q$};
			\end{scope}
		\end{tikzpicture}
		\caption{ABJ anomaly ($p=1$)}
		\label{fig:attach-abj}
	\end{subfigure}
	\caption{A charged operator that crosses the non-invertible defect comes out attached to $V$. (a)~In the critical Ising model, two spins $\sigma$ crossing the Kramers--Wannier line $D$ become disorder operators $\mu$, at the ends of a $\ZZ_2$ line $\eta$. (b)~With an ABJ anomaly, shown in a three-dimensional slice of spacetime, the 't~Hooft loop $T_q$ crossing $D_u$ becomes the boundary of the magnetic surface $V_{uq}$.}
	\label{fig:attach}
\end{figure}

Several well-known non-invertible symmetries are in this class.
\begin{itemize}
	\item \textit{Ising model} ($p=0$). In the critical Ising model the invertible operator is the $\ZZ_2$ line $\eta$, and the charged operator is the spin $\sigma$, with $\lambda=-1$. The non-invertible defect is the Kramers--Wannier duality line $D$, with $D\times D=1+\eta$. It maps $\sigma$ to the disorder operator $\mu$, which sits at the end of an $\eta$ line \cite{Frohlich:2004ef}, see \cref{fig:attach-ising},
	\begin{equation}\label{eq:ising-attach}
		\sigma(x)\,\sigma(y)\;\longmapsto\;\mu(x)\,\eta(\gamma)\,\mu(y)\,,\qquad \partial\gamma=\{x,y\}\,.
	\end{equation}
	\item \textit{Duality defects} ($p=1$). A four-dimensional theory that is invariant under gauging a $\ZZ_N$ one-form symmetry has a duality defect $D$~\cite{Choi:2021kmx,Kaidi:2021xfk}. $V$ is a generator of the one-form symmetry, $T$ is a line of unit charge, and $D$ maps $T$ to a line $\Tt$ on the boundary of $V$.
	\item \textit{ABJ anomaly} ($p=1$). A $U(1)$ gauge theory with an ABJ anomaly has non-invertible chiral symmetry defects $D_u$, with $u \in \mathbb{Q}$~\cite{Choi:2022jqy,Cordova:2022ieu}, and a $U(1)^{(1)}_m$ magnetic one-form symmetry generated by $V_\beta=\exp\big( i\beta \oint F\big)$. Its charged operators are the 't~Hooft lines $T_q$ of magnetic charge $q$, and $D_u$ acts on $T_q$ by attaching $V_{uq}$, see \cref{fig:attach-abj}.
\end{itemize}
	
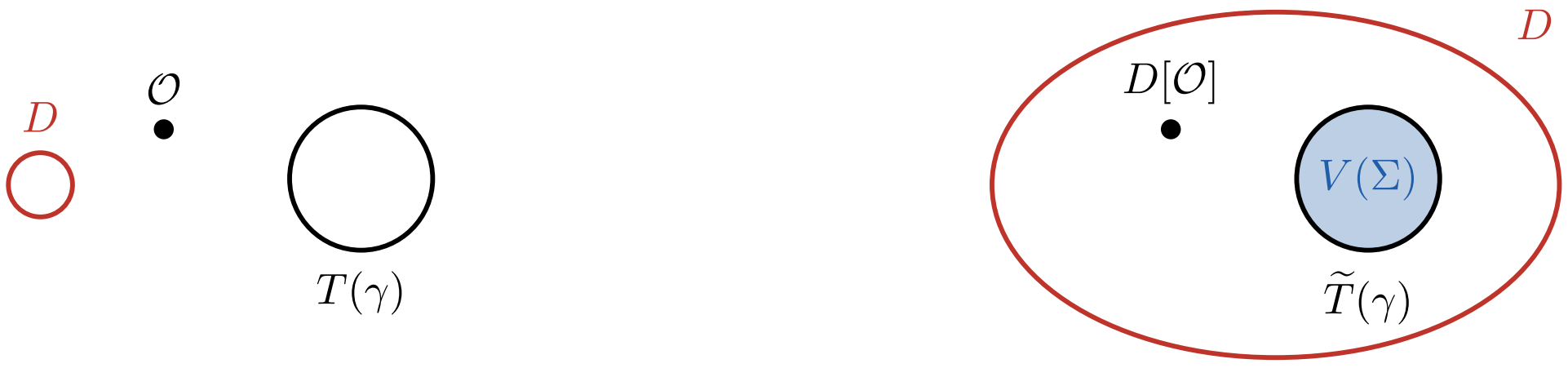
\begin{figure}[t]
	\centering
	\definecolor{Dcol}{RGB}{190,52,42}   
	\definecolor{Vcol}{RGB}{33,94,170}   
	\tikzset{
		defect/.style={Dcol, line width=1.1pt},
		vsurf/.style={fill=Vcol, fill opacity=0.3},
		charged/.style={black, line width=1.1pt},
		pt/.style={circle, fill=black, inner sep=0pt, minimum size=4.6pt},
		lab/.style={font=\small},
	}
	\def\Opos{-0.85,0.45}\def\Tpos{0.75,0.05}\def\Trad{0.58}
	\begin{subfigure}[b]{0.46\textwidth}
		\centering
		\begin{tikzpicture}[line cap=round]
			\path (-2.75,-1.5) (2.75,1.55); 
			\coordinate (c) at (-1.85,0);
			\draw[defect] (c) circle [radius=0.26];
			\node[lab, text=Dcol] at ($(c)+(0,0.55)$) {$D$};
			\node[pt] (O) at (\Opos) {};
			\node[lab, above=2pt] at (O) {$\cO$};
			\coordinate (T) at (\Tpos);
			\draw[charged] (T) circle [radius=\Trad];
			\node[lab, below=1pt] at ($(T)+(0,-\Trad)$) {$T(\gamma)$};
		\end{tikzpicture}
		\caption{Nucleate}
		\label{fig:ward-nucleate}
	\end{subfigure}
	\hfill
	\begin{subfigure}[b]{0.46\textwidth}
		\centering
		\begin{tikzpicture}[line cap=round]
			\path (-2.75,-1.5) (2.75,1.55); 
			\draw[defect] (0,0) ellipse [x radius=2.3, y radius=1.4];
			\node[lab, text=Dcol] at (2.1,1.3) {$D$};
			\node[pt] (O) at (\Opos) {};
			\node[lab, above=2pt] at (O) {$D[\cO]$};
			\coordinate (T) at (\Tpos);
			\fill[vsurf] (T) circle [radius=\Trad];
			\draw[charged] (T) circle [radius=\Trad];
			\node[lab, text=Vcol] at (T) {$V(\Sigma)$};
			\node[lab, below=1pt] at ($(T)+(0,-\Trad)$) {$\Tt(\gamma)$};
		\end{tikzpicture}
		\caption{Inflate}
		\label{fig:ward-inflate}
	\end{subfigure}
	\caption{Derivation of the Ward identity in \cref{eq:ward}, drawn for $p=1$. (a)~A small bubble of $D$ is nucleated away from the insertions. (b)~The bubble is inflated and replaces the operators that it crosses by their images: $\cO$ becomes $D[\cO]$, and $T(\gamma)$ becomes $\Tt(\gamma)$ on the boundary of $V(\Sigma)$. If $D$ is unbroken, the bubble disappears at infinity.}
	\label{fig:ward}
\end{figure}

\paragraph{A useful Ward identity.} Like any symmetry, tether symmetries imply Ward identities. Examples have been worked out extensively in the literature. For instance, for topological lines in two dimensions~\cite{Chang:2018iay} and for the non-invertible chiral symmetry~\cite{Choi:2022jqy,Cordova:2022ieu,Copetti:2023mcq}. We will only need a simple one, in flat space and in a vacuum where $D$ is not spontaneously broken. The derivation is shown in \cref{fig:ward}. A small bubble of $D$ is nucleated away from the operator insertions\footnote{This may exclude the chiral symmetry operators at irrational angles~\cite{Karasik:2022kkq,GarciaEtxebarria:2022jky,Arbalestrier:2024oqg}, for which it is not clear that a bubble is a finite number~\cite{Shao:2023gho,Arbalestrier:2024oqg}.} and inflated to infinity, where it disappears because the vacuum is invariant. On the way it sweeps across the insertions and replaces each of them by its image, $\cO\mapsto D[\cO]$. On some operators $D$ may act invertibly, like an ordinary symmetry. On $T$ it does not: by \cref{eq:D-attach}, $T$ comes out tethered to $V$. For a correlation function with a single $T$ this gives
\begin{equation}\label{eq:ward}
	\vev{T(\gamma)\,\cO_1\cdots\cO_n}=\vev{\Tt(\gamma)\,V(\Sigma)\,D[\cO_1]\cdots D[\cO_n]}\,,\qquad \partial\Sigma=\gamma\,.
\end{equation}
In particular, $\vev{T(\gamma)}=\vev{\Tt(\gamma)\,V(\Sigma)}$: if the tether symmetry is unbroken, the genuine operator $T$ has the same expectation value as $\Tt$ on the boundary of an open $V$.

\subsection{Spontaneously broken symmetries}
\label{subsec:ssb}

Here we collect some known facts about gapped and gapless vacua with spontaneously broken symmetries. By a vacuum $v$ we mean a state that satisfies cluster decomposition, and $\vev{\cdots}_v$ denotes correlation functions in it.

\paragraph{Symmetry operators and the vacuum.} Consider a zero-form symmetry, invertible or not, with topological operators $U$ of codimension one. A small bubble of $U$ can be nucleated from the vacuum and then blown up. As it grows, it sweeps across the operator insertions and replaces each of them by its image under the symmetry, $\cO\mapsto U[\cO]$. If the symmetry is not spontaneously broken, the vacuum is invariant and the bubble smoothly disappears at infinity. The net result is the Ward identity
\begin{equation}\label{eq:ssb-ward}
	\vev{\cO_1\cdots\cO_n}_v=\vev{U[\cO_1]\cdots U[\cO_n]}_v\,.
\end{equation}
If the symmetry is spontaneously broken, the vacuum is not invariant. The inside of the bubble is then a different vacuum, $v'\neq v$,\footnote{For a non-invertible symmetry $v'$ can be a sum of several vacua.} and $U$ is an interface between the two. The bubble can still be blown up, but it does not disappear at infinity. Instead, it acts on the boundary conditions that select the vacuum, changing it. \Cref{eq:ssb-ward} no longer holds, its analogue relates correlation functions in $v$ to correlation functions in $v'$.

\paragraph{Order parameters.} Whether a symmetry is spontaneously broken is diagnosed by an order parameter. For a $p$-form symmetry this is the expectation value of a charged operator $\cO(\gamma)$, supported on a closed $p$-dimensional manifold $\gamma$~\cite{Gaiotto:2014kfa}. For large $\gamma$ it generally obeys
\begin{equation}\label{eq:ssb-laws}
	\vev{\cO(\gamma)}\sim e^{-m\,\mathrm{Vol}(\gamma)}\quad\text{(perimeter law)}\quad\text{or}\quad
	\vev{\cO(\gamma)}\sim e^{-\kappa\,\mathrm{Vol}(\Sigma)}\quad\text{(area law)}\,,
\end{equation}
where $\Sigma$ is the minimal surface with $\partial\Sigma=\gamma$. A perimeter law can be removed by a local counterterm on $\gamma$, leaving behind a non-zero expectation value. In this case the symmetry is spontaneously broken. An area law cannot be removed, the expectation value vanishes for large $\gamma$, and the symmetry is unbroken. The familiar criterion for zero-form symmetries is the case $p=0$. There, $\gamma$ is a pair of points, the area law is the exponential decay of $\vev{\cO(x)\,\cO^\dagger(y)}$, and the perimeter law is long-range order, $\vev{\cO}\neq0$.

In a gapped vacuum the distinction is sharp, because at distances much longer than the inverse gap every operator either vanishes or becomes topological. An operator with an area law vanishes. An operator with a perimeter law becomes, once the counterterm is subtracted, a non-zero topological operator. If $\gamma$ is contractible and links nothing, it is just a number,
\begin{equation}\label{eq:ssb-gapped-vev}
	\cO(\gamma)=\vev{\cO}\cdot 1\,,\qquad \vev{\cO}\neq 0\,.
\end{equation}

\paragraph{Discrete symmetries: open symmetry operators.} If a symmetry is discrete, an additional diagnostic is whether a symmetry operator can be cut open, namely, whether $U(\Sigma)$ can be placed on a manifold with an edge $\partial\Sigma$ at no energy cost. If the symmetry is not spontaneously broken it can. If the symmetry is spontaneously broken it cannot, because a domain wall must be attached to the edge.

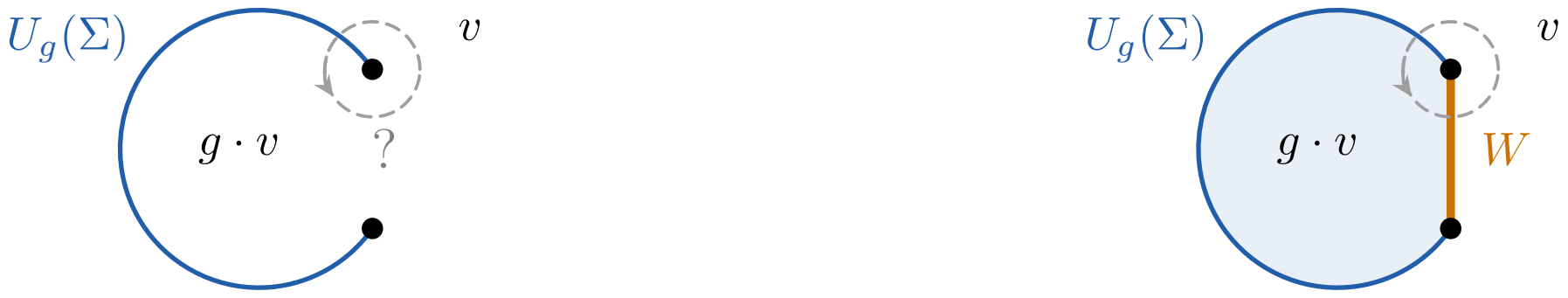
\begin{figure}[t]
	\centering
	\definecolor{Vcol}{RGB}{33,94,170}   
	\definecolor{Wcol}{RGB}{204,112,0}   
	\tikzset{
		vline/.style={Vcol, line width=1pt},
		wall/.style={Wcol, line width=1.8pt},
		orbit/.style={gray!75, line width=0.7pt, densely dashed},
		move/.style={gray!75, line width=0.7pt, -{Stealth[length=4.5pt,width=4pt]}},
		pt/.style={circle, fill=black, inner sep=0pt, minimum size=4.6pt},
		lab/.style={font=\small},
	}
	\def\Rcirc{1.05}\def\gapang{35}\def\rloop{0.36}
	\begin{subfigure}[b]{0.46\textwidth}
		\centering
		\begin{tikzpicture}[line cap=round]
			\path (-2.3,-1.3) (2.3,1.45); 
			\coordinate (a) at (\gapang:\Rcirc);
			\coordinate (b) at (-\gapang:\Rcirc);
			\draw[vline] (a) arc [start angle=\gapang, end angle=360-\gapang, radius=\Rcirc];
			\node[lab, text=Vcol] at (150:\Rcirc+0.62) {$U_g(\Sigma)$};
			\draw[orbit] (a) circle [radius=\rloop];
			\draw[move] ($(a)+(165:\rloop)$) arc [start angle=165, end angle=215, radius=\rloop];
			\node[pt] at (a) {};
			\node[pt] at (b) {};
			\node[lab] at (1.6,0.9) {$v$};
			\node[lab] at (-0.15,0) {$g\cdot v$};
			\node[font=\large, gray] at (0.95,0) {?};
		\end{tikzpicture}
		\caption{Inconsistent}
		\label{fig:open-inconsistent}
	\end{subfigure}
	\hfill
	\begin{subfigure}[b]{0.46\textwidth}
		\centering
		\begin{tikzpicture}[line cap=round]
			\path (-2.3,-1.3) (2.3,1.45); 
			\coordinate (a) at (\gapang:\Rcirc);
			\coordinate (b) at (-\gapang:\Rcirc);
			\fill[Vcol!10] (a) arc [start angle=\gapang, end angle=360-\gapang, radius=\Rcirc] -- cycle;
			\draw[vline] (a) arc [start angle=\gapang, end angle=360-\gapang, radius=\Rcirc];
			\draw[wall] (a) -- node[pos=0.5, right=2pt, lab, text=Wcol] {$W$} (b);
			\node[lab, text=Vcol] at (150:\Rcirc+0.62) {$U_g(\Sigma)$};
			\draw[orbit] (a) circle [radius=\rloop];
			\draw[move] ($(a)+(165:\rloop)$) arc [start angle=165, end angle=215, radius=\rloop];
			\node[pt] at (a) {};
			\node[pt] at (b) {};
			\node[lab] at (1.6,0.9) {$v$};
			\node[lab] at (-0.15,0) {$g\cdot v$};
		\end{tikzpicture}
		\caption{Resolved by a domain wall}
		\label{fig:open-wall}
	\end{subfigure}
	\caption{An open symmetry operator $U_g(\Sigma)$ of a spontaneously broken symmetry, in a two-dimensional slice transverse to its edge $\partial\Sigma$ (black dots). Crossing $U_g$ takes the vacuum from $v$ to $g\cdot v$. (a)~Going around the edge (dashed) crosses $U_g$ once, so the vacuum does not come back to itself. (b)~The inconsistency is resolved by a domain wall $W$ that ends on the edge, across which the vacuum goes back from $g\cdot v$ to $v$. The operator $U_g$ is topological, while $W$ has a tension.}
	\label{fig:open}
\end{figure}

The argument is simplest for a zero-form symmetry, see \cref{fig:open}. Take an open $U_g(\Sigma)$ in a vacuum $v$ where $g$ is spontaneously broken. Then, $U_g$ is an interface between $v$ and $g\cdot v$. The edge $\partial\Sigma$ has codimension two, so we can go around it along a small circle, which crosses $\Sigma$ exactly once. Starting in $v$, we would come back in $g\cdot v$, which is inconsistent. Somewhere along the circle the vacuum has to change back to $v$. Since the symmetry is discrete, this happens across a domain wall $W$ that ends on the edge, $\partial W=\partial\Sigma$. Unlike $U_g$, the domain wall is not topological. It has a tension $\tau$ and it sits on the minimal surface that ends on $\partial\Sigma$, so the open operator obeys an area law,
\begin{equation}\label{eq:ssb-open}
	\vev{U_g(\Sigma)}_v\sim e^{-\tau\,\mathrm{Vol}(W)}\,.
\end{equation}

The prototype is the Ising model (see \cite{Kadanoff:1970kz} or \cite{Fradkin:2016ksx} for a modern account), where an open $\ZZ_2$ line $\eta$ ends on disorder operators $\mu$. In the ordered phase the two endpoints are joined by a domain wall and $\vev{\mu(x)\,\eta\,\mu(y)}\sim e^{-\tau|x-y|}$, while in the disordered phase no domain wall is needed and $\vev{\mu(x)\,\eta\,\mu(y)}$ tends to a non-zero constant. In gauge theory the argument goes back to 't~Hooft~\cite{tHooft:1977nqb}, who used it to show that a spontaneously broken magnetic $\ZZ_N$ symmetry confines quarks in $2+1$ dimensions. In modern language, the worldlines of probe quarks are Wilson lines, which are charged under the electric $\ZZ_N$ one-form symmetry of $SU(N)$ gauge theory. The magnetic symmetry is its dual, the zero-form symmetry that appears when the electric symmetry is gauged. Its operators cannot be opened in a gauge invariant way unless a Wilson line is placed on the edge, so the edge of an open magnetic symmetry operator is the worldline of a quark. If the magnetic symmetry is spontaneously broken, a domain wall is attached to this worldline, as in \cref{eq:ssb-open}, and this wall is the confining string. This agrees with the electric description, where confinement means that the electric symmetry is unbroken: the dual of an unbroken symmetry is spontaneously broken.\footnote{The dual of an unbroken symmetry is spontaneously broken in gapped vacua without SPT phases.} The domain wall argument applies equally well to higher-form symmetries, with the wall replaced by a dynamical object of codimension $p+1$, such as a string for a one-form symmetry in four dimensions.

In a gapped vacuum these statements become exact. A $p$-form symmetry with $p\leq1$ is unbroken if and only if its operators admit a topological boundary condition, with which they can be cut open without changing any correlation function~\cite{Cordova:2019bsd}. If the symmetry is spontaneously broken, the open operator vanishes at long distances, in agreement with \cref{eq:ssb-open}.

\paragraph{Continuous symmetries: pole in the current two-point function.} For continuous symmetries we use a familiar feature as the definition, following C\'ordova, Dumitrescu and Intriligator (CDI)~\cite{Cordova:2018cvg}: the symmetry is spontaneously broken if the two-point function of its current has a pole at zero momentum, which is the Goldstone boson. For a one-form symmetry in four dimensions, with current $J_{\mu\nu}$,
\begin{equation}\label{eq:ssb-pole}
	\vev{J_{\mu\nu}(k)\,J_{\rho\sigma}(-k)}=\mathsf{J}(k^2)\,\big(P_{\mu\sigma}P_{\nu\rho}-P_{\mu\rho}P_{\nu\sigma}\big)\,,\qquad P_{\mu\nu}=\delta_{\mu\nu}-\frac{k_\mu k_\nu}{k^2}\,,
\end{equation}
and the symmetry is spontaneously broken if $\mathsf{J}(0)\neq0$. This is more restrictive than having a massless photon. For the magnetic symmetry of a $U(1)$ gauge theory $\mathsf{J}(k^2)\propto e^2(k)$, the gauge coupling at the scale $k$. In massless QED$_4$ it runs logarithmically to zero in the infrared, so $\mathsf{J}(0)=0$ and the magnetic symmetry is not spontaneously broken~\cite{Cordova:2018cvg}.\footnote{We thank Diego Delmastro for discussions regarding the magnetic symmetry of QED$_4$ and its vacuum realization.}

\section{Gapped vacua}
\label{sec:gapped}

Consider a quantum field theory with a tether symmetry, as defined in \cref{subsec:tether_sym}, in a gapped vacuum $v$. In this section we show three statements about the realization of the symmetry in $v$.

\subsection{Three statements}
\label{subsec:statements}

\begin{statement}\label{st:V-unbroken}
	In a gapped vacuum where $D$ is not spontaneously broken, if $T$ has an expectation value then $V$ is not spontaneously broken.
\end{statement}

If $D$ is not spontaneously broken, the Ward identity in \cref{eq:ward} holds in $v$. With no other insertions it reads
\begin{equation}\label{eq:gapped-open}
	\vev{\Tt(\gamma)\,V(\Sigma)}_v=\vev{T(\gamma)}_v\,,\qquad \partial\Sigma=\gamma\,.
\end{equation}
If $T(\gamma)$ has an expectation value, so does the open operator $\Tt(\gamma)\,V(\Sigma)$. As we saw in \cref{subsec:ssb}, in a gapped vacuum an operator that does not vanish at long distances becomes topological. Hence $\Tt$ flows to a topological boundary condition for $V$, which is therefore not spontaneously broken.

\begin{statement}\label{st:D-broken}
	In a gapped vacuum where $T$ is charged under $V$ and either $T(\gamma)$ or $\Tt(\gamma)\,V(\Sigma)$ has an expectation value, the non-invertible defect $D$ is spontaneously broken.
\end{statement}

Suppose that $T$ is charged under $V$, i.e. $\lambda \neq 1$. Then $T(\gamma)$ is an order parameter for $V$: it can have an expectation value only if $V$ is spontaneously broken. By \cref{st:V-unbroken}, if $D$ is unbroken, it can have one only if $V$ is unbroken. Hence, in a gapped vacuum invariant under $D$, $\vev{T(\gamma)}_v=0$ and, by \cref{eq:gapped-open}, $\vev{\Tt(\gamma)\,V(\Sigma)}_v=0$ as well, i.e. the vacuum is neither ordered nor disordered. Conversely, if either
expectation value is non-zero, $D$ is spontaneously broken.

\begin{statement}\label{st:G-broken}
	Suppose that $D$ attaches a non-trivial element of $G$ to every genuine operator charged under $G$. In a gapped vacuum where $G$ is completely broken, the non-invertible defect $D$ is spontaneously broken.
\end{statement}

If $G$ is completely broken, none of its non-trivial elements admits a topological boundary condition. On the other hand, since $G$ is spontaneously broken, some genuine operator $\cO$ charged under it has an expectation value. By assumption, $D$ maps $\cO$ to an operator on the boundary of an open non-trivial element of $G$, which has no expectation value. If $D$ were unbroken, the two expectation values would be equal by \cref{eq:ward}. Hence $D$ is spontaneously broken.


\subsection{Examples}
\label{subsec:examples_gapped}

We now present examples that flesh out these statements and show how they fit within the literature.

\paragraph{The tricritical Ising model.} The simplest example is in two dimensions, with $p=0$. The tricritical Ising CFT has six simple topological lines~\cite{Chang:2018iay},
\begin{equation}\label{eq:tci-lines}
	1\,,\quad \eta\,,\quad D\,,\quad W\,,\quad \eta W\,,\quad WD\,,\quad\text{with}\quad D\times D=1+\eta\,,\quad W\times W=1+W\,,
\end{equation}
where $\eta$ generates a $\ZZ_2$ symmetry and $D$ is a Kramers--Wannier line. We deform the CFT by the subleading energy operator $\varepsilon'$, the only relevant operator that preserves $D$~\cite{Chang:2018iay}. Of the six lines, $1$, $\eta$ and $D$ are preserved, while $W$, $\eta W$ and $WD$ are broken. With the spin field $\sigma$ and the disorder operator $\mu$, the preserved lines form a tether symmetry of the deformed theory: in the notation of \cref{subsec:tether_sym},
\begin{equation}\label{eq:tci-map}
	V=\eta\,,\qquad T=\sigma\,,\qquad \Tt=\mu\,,\qquad \lambda=-1\,.
\end{equation}
The vacua depend on the sign of the coupling. For one sign the theory flows to the Ising CFT. The vacuum is gapless and invariant under $D$, and neither $\sigma$ nor $\mu$ has an expectation value. For the other sign the theory is gapped and has three vacua~\cite{Huse:1984mn,Chang:2018iay}: two ordered ones, $v_\pm$, where $\vev{\sigma}\neq0$, and a disordered one, $v_0$, where $\vev{\sigma}=0$. The preserved lines act on them as~\cite{Chang:2018iay,Bhardwaj:2023idu}
\begin{equation}\label{eq:tci-vacua}
	\eta:\quad v_+\longleftrightarrow v_-\,,\quad v_0\longmapsto v_0\,,\qquad\qquad D:\quad v_\pm\longmapsto v_0\,,\quad v_0\longmapsto v_+\oplus v_-\,.
\end{equation}
In the ordered vacua $v_\pm$,  $\vev{\sigma}\neq0$, so $\eta$ is spontaneously broken. If $D$ were unbroken, \cref{st:V-unbroken} would imply the opposite, namely that $\eta$ is unbroken. Hence $D$ is spontaneously broken, which also follows from \cref{st:D-broken} and agrees with \cref{eq:tci-vacua}.

In the disordered vacuum $v_0$ the roles of $\sigma$ and $\mu$ are exchanged. Here $\eta$ is unbroken,  $\vev{\sigma} = 0$ but $\vev{\mu(x)\,\eta\,\mu(y)} \neq 0$. Again, it follows from \cref{eq:tci-vacua} that $D$ is spontaneously broken in $v_0$, in agreement with \cref{st:D-broken}.

\paragraph{Duality defects.} Consider a theory $\cT$ in $d=2p+2$ dimensions with a finite abelian $p$-form symmetry $G^{(p)}$, and suppose that it is invariant under gauging it,
\begin{equation}\label{eq:self-dual}
	\cT\cong\cT/G^{(p)}\,.
\end{equation}
The gauged theory has a dual symmetry $\hat G^{(p)}$. The operators charged under $G^{(p)}$ are not gauge invariant in $\cT/G^{(p)}$: they become the boundaries of the symmetry operators of $\hat G^{(p)}$. The duality in \cref{eq:self-dual} identifies the two symmetries, mapping each symmetry operator $V_g$ of $\cT$, with $g\in G$, to an operator $\hat V_g$ of the dual symmetry. We call $T_g$ the charged operator that sits on the boundary of $\hat V_g$. Gauging $G^{(p)}$ in half of spacetime gives a topological defect of $\cT$, the duality defect $D$~\cite{Choi:2021kmx,Kaidi:2021xfk}, which acts as
\begin{equation}\label{eq:duality-tether}
	D:\quad T_g(\gamma)\;\longmapsto\;\Tt_g(\gamma)\,V_g(\Sigma)\,.
\end{equation}
For each $g$, the operators $V_g$, $T_g$ and $\Tt_g$ are the $V$, $T$ and $\Tt$ of \cref{subsec:tether_sym}. In general, $T_g$ is charged under some of the symmetry operators, but not necessarily under its own $V_g$. \Cref{st:V-unbroken} holds whether or not $T_g$ is charged under $V_g$. Hence, for every $g$, if $D$ is unbroken in a gapped vacuum,
\begin{equation}\label{eq:duality-criterion}
	\vev{T_g}\neq0\quad\Longrightarrow\quad V_g\ \text{is unbroken}\,.
\end{equation}

\Cref{eq:duality-criterion} constrains how $G^{(p)}$ can be broken in a vacuum invariant under $D$. Suppose that it is broken to a subgroup $K^{(p)}$. The lines $T_g$ with an expectation value are those neutral under the unbroken $K^{(p)}$: their labels form a subgroup $L\subset G$ with $|L|=|G/K|$. If $D$ is unbroken, \cref{eq:ward} gives $\vev{\Tt_g\,V_g}=\vev{T_g}\neq0$ for every $g\in L$, so $V_g$ must be unbroken, i.e.\ $L\subset K$. Hence $|G/K|$ divides $|K|$ or, equivalently, $|G/K|^2$ divides $|G|$. If it does not, $D$ is spontaneously broken. In particular, this is the case if $G^{(p)}$ is completely broken, in agreement with \cref{st:G-broken}, and for any spontaneous breaking if $|G|$ is square-free. In these two cases $D$ must also be spontaneously broken.

For $\ZZ_N^{(1)}$ broken to $\ZZ_{N/k}^{(1)}$ the condition is that $k^2$ divides $N$, i.e.
\begin{equation}
N = lk^2, \quad \quad l \in \mathbb{Z}\,.
\end{equation}
Let $V_h(S)\,T_g(\gamma)=e^{2\pi i hg/N}\,T_g(\gamma)$, with $h,g=0,\dots,N-1$, and let $T_{e,m}$ denote the surface operator
\begin{equation}\label{eq:dyon-surface}
	T_{e,m}(\Sigma)=\Tt_{e,m}(\gamma)\,V_m(\Sigma)\,,\qquad \partial\Sigma=\gamma\,,
\end{equation}
where $\Tt_{e,m}$ is a line of charge $e$ on the boundary of $V_m$, which for $m\neq0$ is not gauge invariant. In this notation $T_{e,0}=T_e$ is a genuine line and $\Tt_{0,g}=\Tt_g$. The action of $D$ on these operators follows from the fusion rule~\cite{Choi:2022zal}
\begin{equation}\label{eq:duality-fusion}
	D\times D=\mathcal{U}\times\cC_0=\cC_0\times\mathcal{U}\,,
\end{equation}
where $\mathcal{U}$ is the charge conjugation defect and $\cC_0$ is the condensation defect, obtained by gauging $\ZZ_N^{(1)}$ on a three-dimensional submanifold. The defect $\mathcal{U}$ maps $T_{e,m}$ to $T_{-e,-m}$. The defect $\cC_0$ does not change the lines that cross it: the only remnant is a line of the quantum symmetry of this gauging, which stays on $\cC_0$~\cite{Choi:2022zal}. Acting with $D$ twice on a line is therefore charge conjugation. Since $D$ maps $T_{1,0}$ to $T_{0,1}$ by \cref{eq:duality-tether}, it must map $T_{0,1}$ to the genuine line $T_{-1,0}$. The labels $(e,m)$ add under fusion, so a general $T_{e,m}$ transforms as
\begin{equation}\label{eq:duality-dyons}
	D:\quad T_{e,m}(\Sigma)\;\longmapsto\;T_{-m,e}(\Sigma)\,.
\end{equation}
Consider now a gapped vacuum in which $\ZZ_N^{(1)}$ is spontaneously broken to $\ZZ_{N/k}^{(1)}$. In such a vacuum the unbroken symmetry operators are generated by $V_k$, and the genuine lines with an expectation value are the $T_g$ with $g$ a multiple of $N/k$. Since $V_k$ is unbroken, it admits a topological boundary condition: there is an integer $a$ such that $\vev{T{_{a,k}}} \neq 0$. If $D$ is unbroken, \cref{eq:gapped-open} implies that $\vev{T_{-k,a}}\neq 0$. Hence $V_a$ admits a topological boundary condition and is therefore unbroken: $a=k\,a'$ for some integer $a'$. We can write $V_a=(V_k)^{a'}$, so that $\vev{(T_{a,k})^{a'}}= \vev{T_{aa',a}}\neq 0$. Finally, acting with $D^2$ on  $\vev{T_{-k,a}}\neq 0$ we learn that  $\vev{T_{k,-a}}\neq 0$. Now, since both $T_{aa',a}$ and $T_{k,-a}$ flow to nonzero topological operators, so does their fusion $\vev{T_{a a'+k,0}} \neq 0$. Its charge $a a' + k$ is therefore a multiple of $N/k$. We conclude that
\begin{equation}\label{eq:residue}
	a'^2\equiv-1\pmod{l}\,.
\end{equation}
We conclude that, in a gapped vacuum with  $\ZZ_N^{(1)}$ broken to $\ZZ_{N/k}^{(1)}$, $D$ must be spontaneously broken unless $N = k^2 l$ with $-1$ a quadratic residue modulo $l$, which is the condition found in~\cite{Apte:2022xtu}. If this condition holds, $\ZZ_N^{(1)}$ may be spontaneously broken while $D$ is not, as in the following example.

\paragraph{The $\mathcal{N}=1^*$ theory with gauge group $SU(4)$.} Consider $\mathcal{N}=4$ super Yang--Mills with gauge group $SU(4)$ at $\tau=i$, which is invariant under gauging its electric $\ZZ_4^{(1)}$ one-form symmetry and therefore has a duality defect $D$~\cite{Choi:2021kmx,Kaidi:2021xfk}. Combined with an $R$-symmetry rotation, which does not affect \cref{eq:duality-dyons}, $D$ survives the mass deformation to the $\mathcal{N}=1^*$ theory, which has seven gapped vacua~\cite{Damia:2023ses}, see \cref{tab:su4}.

\begin{table}[t]
	\centering
	\begin{tabular}{lccc}
		\toprule
		Vacuum & Operators with an expectation value & $\ZZ_4^{(1)}$ & $D$ \\
		\midrule
		$H$ & $T_{1,0}$ & completely broken & broken \\
		$HC^{(0)}_{2,2}$ & $T_{2,0}$, $T_{0,2}$ & broken to $\ZZ_2^{(1)}$ & unbroken \\
		$HC^{(1)}_{2,2}$ & $T_{1,2}$ & broken to $\ZZ_2^{(1)}$ & broken \\
		$C^{(n)}$, $n=0,\dots,3$ & $T_{n,1}$ & unbroken & broken \\
		\bottomrule
	\end{tabular}
	\caption{The seven gapped vacua of the $\mathcal{N}=1^*$ theory with gauge group $SU(4)$ at $\tau=i$, in the notation of~\cite{Damia:2023ses}, with generators of the operators $T_{e,m}$ that have an expectation value.}
	\label{tab:su4}
\end{table}

In the Higgs vacuum $H$ the Wilson line $T_1$ has an expectation value and is charged under $V_1$, so $D$ is spontaneously broken by \cref{st:D-broken}. This is the completely broken case of \cref{st:G-broken}, $k=4$, for which $k^2$ does not divide $N$. In $HC^{(0)}_{2,2}$ and $HC^{(1)}_{2,2}$ the only Wilson line with an expectation value is $T_2$: $V_1$ is spontaneously broken and $V_2$ is not. Since $T_2$ is neutral under $V_2$, \cref{st:D-broken} does not apply, and these vacua are not excluded by the
condition that $k^2$ divides $N$. Indeed $HC^{(0)}_{2,2}$ is invariant under $D$~\cite{Damia:2023ses}. 

In the remaining vacua $D$ is spontaneously broken~\cite{Damia:2023ses}, in agreement with the conditions on the operator $T_{a,k}$ that has an expectation value. In $HC^{(1)}_{2,2}$, $k=2$ and $a=1$, which is not a multiple of $k$, so $D$ is broken even though $N=k^2l$. In the confining vacua $C^{(n)}$, $\ZZ_4^{(1)}$ is unbroken, so $k=1$, $l=4$ and $a'=a=n$, and \cref{eq:residue} has no solution because $-1$ is not a square modulo $4$.

\section{Gapless vacua}
\label{sec:gapless}

Consider now a gapless vacuum. If $D$ is not spontaneously broken, the Ward identity in \cref{eq:gapped-open} still holds. However, without a gap an operator that does not vanish at long distances need not become topological. Hence, even if $\Tt(\gamma)\,V(\Sigma)$ has an expectation value, $\Tt$ need not flow to a topological boundary condition for $V$, and the arguments of \cref{sec:gapped} fail at their first step. In free Maxwell theory, for instance, an open magnetic symmetry operator is a Wilson line of fractional charge on its edge, $V_\beta(\Sigma)=\exp\big(i\beta\oint_{\partial\Sigma}A\big)$. It has a perimeter law, even though the magnetic symmetry is spontaneously broken.

In this section we study one tether symmetry in such vacua, the non-invertible chiral symmetry of a four-dimensional $U(1)$ gauge theory with an ABJ anomaly~\cite{Choi:2022jqy,Cordova:2022ieu}. Let us briefly recall how it arises. Let $F$ be the field strength of the gauge field, $j_m^{(2)}$ the current of the magnetic one-form symmetry, with $\star j_m^{(2)}=F/2\pi$, and $j_A^{(1)}$ the current of a $U(1)_A$ axial symmetry with an ABJ anomaly,
\begin{equation}\label{eq:abj}
	d\star j_A^{(1)}=\frac{K}{2}\,\star j_m^{(2)}\wedge\star j_m^{(2)}\,,\qquad K\in\ZZ\,.
\end{equation}
The current is not conserved, and no improvement of it is both conserved and gauge invariant. Nevertheless, for a rotation by a rational angle, $\alpha=2\pi u/K$ with $u\in\mathbb{Q}$, a gauge-invariant topological defect $D_u$ exists~\cite{Choi:2022jqy,Cordova:2022ieu}. It is the naive operator $\exp\big(i\alpha\oint\star j_A^{(1)}\big)$, dressed with a topological field theory on its worldvolume. It is invertible only if $u$ is an integer.

On local operators $D_u$ acts as the chiral rotation. An operator $\cO$ of axial charge $a$ is mapped to
\begin{equation}\label{eq:abj-local}
	D_u:\quad \cO\;\longmapsto\;e^{2\pi i\,ua/K}\,\cO\,.
\end{equation}
It also acts on line operators, an 't~Hooft line $T_q$ of magnetic charge $q$ that crosses $D_u$ acquires electric charge $uq$. For fractional $uq$ this is not a genuine line, $T_q$ comes out on the boundary of a surface operator,
\begin{equation}\label{eq:abj-attach}
	D_u:\quad T_q(\gamma)\;\longmapsto\;\Tt_q(\gamma)\,V_{uq}(\Sigma)\,,\qquad V_\beta(\Sigma)=\exp\Big(i\beta\int_\Sigma F\Big)\,,\qquad \partial\Sigma=\gamma\,.
\end{equation}
On a closed surface, $V_\beta$ is the symmetry operator of the magnetic one-form symmetry $U(1)^{(1)}_m$, under which $T_q$ has charge $q$. This is a tether symmetry: in the notation of \cref{subsec:tether_sym}, $V=V_{uq}$, $T=T_q$ and $D=D_u$, with $G=U(1)^{(1)}_m$ and $\lambda=e^{2\pi i\,uq^2}$. We will refer to symmetries with this structure (see for instance~\cite{Damia:2022bcd,Choi:2022fgx,Yokokura:2022alv,Putrov:2023jqi}) as ABJ-like symmetries, even if they do not arise from an ABJ anomaly. Our analysis will only apply to four spacetime dimensions.

A spontaneously broken $U(1)^{(1)}_m$ has a Goldstone boson, the photon~\cite{Gaiotto:2014kfa,Hofman:2018lfz}, so the vacuum is necessarily gapless. We show that the conclusion of \cref{st:G-broken} nevertheless holds, if $U(1)^{(1)}_m$ is completely broken, every non-invertible $D_u$ is spontaneously broken. If a discrete subgroup of $U(1)^{(1)}_m$ remains unbroken, some of them may remain unbroken. We give two independent arguments.

The first argument, in \cref{subsec:top-ops}, is close in spirit to the one for gapped vacua. It uses the defects $D_u$ and their action on 't~Hooft lines. Without a gap this is not enough, and one further input is needed, the infrared coupling of the photon. The second argument, in \cref{subsec:current}, uses current algebra. It follows the proof of the analogous statement for the abelian 2-group~\cite{Cordova:2018cvg}, which we review in \cref{subsec:abj-2group}. It also shows that the infrared necessarily contains a Goldstone boson, whose coupling to $f\wedge f$ is fixed by the anomaly.

Throughout this section we assume that the deep infrared is a unitary conformal field theory $\CFTIR$, deformed by irrelevant operators. With this assumption the definition of spontaneous breaking in \cref{subsec:ssb} becomes a statement about $\CFTIR$. The current of a continuous symmetry flows to an operator of $\CFTIR$. For the magnetic symmetry, its two-point function there is \cref{eq:ssb-pole} with $\mathsf{J}(k^2)$ replaced by the constant $\mathsf{J}(0)$. In a unitary theory an operator with vanishing two-point function is zero. Hence the pole is present, $\mathsf{J}(0)\neq0$, if and only if the current is a non-zero operator of $\CFTIR$. That is, the symmetry is spontaneously broken if and only if its current survives in the deep infrared~\cite{Cordova:2018cvg}. For $U(1)^{(1)}_m$ this means that $\CFTIR$ contains a free photon with non-zero coupling.


\subsection{Topological operators}
\label{subsec:top-ops}

Consider a four-dimensional theory with an ABJ-like symmetry, as described at the beginning of this section.

\begin{definition}\label{def:Zk}
	$U(1)^{(1)}_m$ is \emph{spontaneously broken to $\ZZ_k$} if
	\begin{enumerate}[label=(\roman*)]
		\item\label{it:Zk-pole} $j_m$ flows to a non-zero operator $j_m^{\IR}$ of $\CFTIR$, that is, $\mathsf{J}(0)\neq0$ in \cref{eq:ssb-pole};
		\item\label{it:Zk-lines} the 't~Hooft lines $T_{nk}$, with $n\in\ZZ$, obey a perimeter law, and all the others an area law.
	\end{enumerate}
\end{definition}

\begin{theorem}\label{thm:top}
	In a vacuum where $U(1)^{(1)}_m$ is spontaneously broken to $\ZZ_k$, every $D_u$ with $uk^2\notin\ZZ$ is spontaneously broken. In particular, if $U(1)^{(1)}_m$ is completely broken, i.e.\ $k=1$, every non-invertible $D_u$ is spontaneously broken.
\end{theorem}

We argue by contradiction. Suppose that $D_u$ is not spontaneously broken. Then the Ward identity in \cref{eq:ward} holds. We apply it to $T_k(\gamma)$, with and without an insertion of $j_m$, which is invariant under $D_u$, and take the ratio,\footnote{Note that, in our setup, both denominators are non-zero, the left one by condition~\ref{it:Zk-lines}, and the right one because the two are equal by \cref{eq:gapped-open}.}
\begin{equation}\label{eq:top-ward}
	\frac{\vev{j_m(x)\,T_k(\gamma)}}{\vev{T_k(\gamma)}}=\frac{\vev{j_m(x)\,\Tt_k(\gamma)\,V_{uk}(\Sigma)}}{\vev{\Tt_k(\gamma)\,V_{uk}(\Sigma)}}\,,\qquad \partial\Sigma=\gamma\,.
\end{equation}
This identity is exact along the RG flow. We evaluate it in the infrared, with $\gamma$ large and far from $x$. Condition~\ref{it:Zk-pole} implies that $\star j_m^{\IR}$ is proportional to the field strength $f=da$ of a free photon with coupling $e\neq0$. By condition~\ref{it:Zk-lines}, $T_k$ is the minimal line that flows to a non-zero line operator of $\CFTIR$. We choose the duality frame and the normalization of $f$ so that $T_k$ has unit magnetic charge in the IR. Since $\oint\star j_m=k$,
\begin{equation}\label{eq:top-IR}
	\star j_m^{\IR}=\frac{k}{2\pi}\,f\,,\quad\text{and therefore}\quad V_{uk}(\Sigma)\;\xrightarrow{\;\text{RG}\;}\;\exp\Big(iuk^2\int_{\Sigma}f\Big)\,.
\end{equation}
Hence, we can replace $j_m$ by $f$ in \cref{eq:top-ward}. Since $U(1)^{(1)}_m$ is exact along the RG-flow, $T_k$ and $\Tt_k$ have the same magnetic charge in the IR. They may, however, be dressed by Wilson lines and by line operators in sectors decoupled from the photon.\footnote{A UV line may also flow to a sum of IR lines~\cite{Gaiotto:2009hg}. For finite sums the argument still goes through.} The latter factor out and cancel in each ratio, since $f$ belongs to the Maxwell sector. By linearity of Maxwell's equations, we can subtract the field of the Wilson line dressing $T_k$ from both sides. This also takes care of a possible infrared $\theta$-angle, which induces the same electric charge on both lines by the Witten effect~\cite{Witten:1979ey}. We thus take $T_k$ to be purely magnetic and keep only the relative electric dressing of $\Tt_k$.

The 't~Hooft line imposes on the path integral that $f$ is singular on $\gamma$, with magnetic flux $\int_{S^2}f=2\pi$ through any small sphere around it. The field strength then splits as $f=f_{\mathrm{mon}}+f'$, where $f_{\mathrm{mon}}$ is the classical field of the monopole, which carries this flux, and $f'=da'$ is the fluctuation, which carries none. The mixed term in the kinetic action vanishes, so the path integral splits as well, $e^{-S[a]}=e^{-S_{\mathrm{mon}}}\,e^{-S[a']}$. The constant $e^{-S_{\mathrm{mon}}}$ cancels in the ratios, and what remains are correlation functions of $a'$ without the monopole, which we write $\vev{\cdots}_0$.

On the left-hand side we have
\begin{equation}\label{eq:top-lhs}
	\frac{\vev{f(x)\,T_k(\gamma)}}{\vev{T_k(\gamma)}}=f_{\mathrm{mon}}(x)+\vev{f'(x)}_0=f_{\mathrm{mon}}(x)\,.
\end{equation}
On the right-hand side we are left with a Wilson line of charge $n$, the difference between the electric charges of $\Tt_k$ and $T_k$.\footnote{Since the magnetic symmetry is $U(1)^{(1)}_m$, the photon is compact and electric charges are quantized. } Together with the surface operator in \cref{eq:top-IR}, the Wilson line gives an exponential of the field, which splits into a number $c$ times a Wilson loop of the fluctuation,
\begin{equation}\label{eq:top-wilson}
	e^{iuk^2\int_\Sigma f}\,e^{in\oint_\gamma a}=c\,e^{iq\oint_\gamma a'}\,,\qquad q=uk^2+n\,,
\end{equation}
where $c$ depends only on the monopole background and cancels in the ratio. Hence
\begin{equation}\label{eq:top-rhs}
	\frac{\vev{f(x)\,\Tt_k(\gamma)\,V_{uk}(\Sigma)}}{\vev{\Tt_k(\gamma)\,V_{uk}(\Sigma)}}
	=f_{\mathrm{mon}}(x)+\frac{\vev{f'(x)\,e^{iq\oint_\gamma a'}}_0}{\vev{e^{iq\oint_\gamma a'}}_0}
	=f_{\mathrm{mon}}(x)+iq\oint_\gamma dy^\rho\,\vev{f'(x)\,a'_\rho(y)}_0\,,
\end{equation}
where in the last step we expanded the exponentials and used Wick's theorem, which is exact for the free field $a'$.

The two sides differ by the last term in \cref{eq:top-rhs}, which is the field at $x$ of a Wilson loop of charge $q$. To see that it does not vanish, take $\gamma$ to be a large rectangle and $x$ much closer to one of its temporal sides than to the other three. In the limit where this side becomes an infinite straight line, we find
\begin{equation}\label{eq:top-coulomb}
	iq\int_{-\infty}^{\infty}d\tau\,\vev{f'_{0i}(x)\,a'_0(\tau,\vec 0)}_0
	=-iq\,\frac{e^2}{4\pi^2}\,\partial_i\int_{-\infty}^{\infty}\frac{d\tau}{\tau^2+r^2}
	=iq\,\frac{e^2}{4\pi r^2}\,\hat r_i\,,
\end{equation}
where $r$ is the distance from the line. This is the familiar Coulomb field in Euclidean signature. It does not vanish, because $e\neq0$ by condition~\ref{it:Zk-pole} and $q\neq0$ for $uk^2\notin\ZZ$. This contradicts \cref{eq:top-ward}. Hence $D_u$ is spontaneously broken.


\subsection{Current algebra}

We now set aside the topological operators and use current algebra. This gives a second proof of \cref{thm:top}. It also shows that the infrared contains a Goldstone boson whose coupling to $f\wedge f$ is fixed by the anomaly. This coupling determines which defects $D_u$ are spontaneously broken, and in general they include defects that \cref{thm:top} does not constrain. At first sight, a current algebra argument may seem surprising, since the non-invertible chiral symmetry has no current that is both conserved and gauge invariant. As we will see, however, the non-conservation equation \cref{eq:abj} is enough.


\subsubsection{Warm-up: the abelian 2-group}
\label{subsec:abj-2group}
 Consider a four-dimensional theory with the continuous 2-group symmetry
\cite{Cordova:2018cvg}
\begin{equation}
U(1)^{(0)}_A\times_{\hat\kappa_A}U(1)^{(1)}_B .
\end{equation} Its currents are a 1-form current $j_A^{(1)}$ and a
2-form current $j_B^{(2)}$. Both are conserved, but a background gauge transformation of $U(1)_A$ with parameter
$\lambda_A$ shifts the background of $U(1)_B$ by $\frac{\hat\kappa_A}{2\pi}\lambda_A F_A$. 

A typical origin is a theory with $U(1)_A\times U(1)_C$ symmetry and a mixed anomaly $\kappa_{AAC}\neq0$, with
$\kappa_{CCC}=0$ so that $U(1)_C$ can be gauged, and $\kappa_{ACC}=0$. After gauging $U(1)_C\rightarrow U(1)_c$, with dynamical gauge field $c$, the magnetic symmetry of the photon
$c$ is $U(1)^{(1)}_B$, and it combines with $U(1)_A$ into a 2-group with $\hat\kappa_A=-\frac{1}{2}\kappa_{AAC}$. (If $\kappa_{ACC}\neq0$, gauging $U(1)_C$ induces an ABJ anomaly for the current $j_A$. We discuss this case in Section~\ref{subsec:current}.)

Among the Ward identities implied by the 2-group symmetry, the one relevant for our purposes relates the three-point function $\langle j_A j_A j_B\rangle$ to the two-point function $\langle j_B j_B\rangle$~\cite{Cordova:2018cvg},
\begin{equation}\label{eq:2group-ward}
\frac{\partial}{\partial x^\mu}\big\langle j^A_\mu(x)\,j^A_\nu(y)\,j^B_{\rho\sigma}(z)\big\rangle
=\frac{\hat\kappa_A}{2\pi}\,\partial^\lambda\delta^{(4)}(x-y)\,\big\langle j^B_{\nu\lambda}(y)\,j^B_{\rho\sigma}(z)\big\rangle ,
\end{equation}
together with the conservation of $j_B$ at $z$. The right-hand side is a contact term supported at $x=y$.

\begin{theorem}[CDI \cite{Cordova:2018cvg}, \S4.3]\label{thm:CDI}
Assume $\hat\kappa_A\neq0$. If $U(1)^{(1)}_B$ is spontaneously broken, then $U(1)^{(0)}_A$ is
spontaneously broken as well.
\end{theorem}

The proof has three steps.

\paragraph{Step 1: conserved currents in a unitary CFT.} Every local operator of $\CFTIR$ is a sum of conformal primaries
and their descendants. The infrared image of a current is therefore a primary part plus descendants. The coefficients
of the descendants carry infrared scales, such as decay constants, since operators of different scaling dimension
appear in one current. Two facts make conservation restrictive. Derivatives map each conformal multiplet into itself,
and raise the level by one, so a conservation equation must hold multiplet by multiplet and level by level. And in a
unitary CFT a descendant that vanishes identically is a null state. This happens only if its primary saturates a
unitarity bound, and only for the corresponding shortening condition \cite{Mack:1975je,Minwalla:1997ka}.

\textit{The 1-form current.} Pulling out one derivative, any vector descendant can be written as
$\partial_\mu\cO+\partial^\nu U_{\mu\nu}+\partial^\nu S_{\mu\nu}$, with $\cO$ a scalar, $U$ antisymmetric and $S$ symmetric
traceless. Imposing
$d\star j_A^{(1)}=0$ term by term:\footnote{The careful reader may worry that the contributions of $\cO$ and $S_{\mu\nu}$ to the divergence could cancel if they belong to the same conformal multiplet at the same level. There is no issue, since we can always take $\cO$ to be a primary by absorbing the gradients of scalar descendants into the $U$ and $S$ terms.}
\begin{itemize}
\item The primary part is conserved and hence saturates the vector unitarity bound, $\Delta=3$.
\item Conservation requires $\partial^2\cO=0$, so $\cO$ is a free scalar $\chi$ of scaling dimension $\Delta=1$.
\item By antisymmetry, $\partial^\mu\partial^\nu U_{\mu\nu}=0$ identically. This is an improvement term and does not contribute to the charge.
\item The last term gives nothing new. If $S$ is a primary, $\partial^\mu\partial^\nu S_{\mu\nu}=0$ implies by unitarity that $\partial^\nu S_{\mu\nu}=0$. If $S$ is a descendant, its conserved divergence is itself an improvement term.
\end{itemize}

\textit{The 2-form current.} Similarly, pulling out one derivative, any 2-form descendant can be written as $dX^{(1)}+\star dY^{(1)}$, with $X^{(1)}$ and $Y^{(1)}$ 1-forms. The second term is an improvement term. The first would be the analogue of $d\chi$, but it cannot appear: if $dX^{(1)}$ is conserved then, being also closed, it obeys the free Maxwell equations, so $X^{(1)}$ would be a vector of scaling dimension $\Delta=1$, below the unitarity bound. In other words, the gauge potential is not a gauge-invariant local operator of $\CFTIR$; the field strength is itself a primary~\cite{Cordova:2018cvg}. Finally, the self-dual and anti-self-dual parts of the primary $j_P^{(2)}$ belong to different conformal multiplets and hence are separately conserved. By self-duality or anti-self-duality, each is also closed. Thus $dj_P^{(2)}=d\star j_P^{(2)}=0$, so $j_P^{(2)}$ is the field strength of a free photon, with scaling dimension $\Delta=2$.

Putting everything together, we have (CDI, eq.~(4.15))
\begin{equation}\label{eq:CDI-decomp}
j_A^{(1)}=j_P^{(1)}+f_\pi\,d\chi+\star dU^{(2)},\qquad j_B^{(2)}=c_B\star f^{(2)}+\star dY^{(1)} .
\end{equation}

Here $j_P^{(1)}$ is a conserved primary of scaling dimension $\Delta=3$, $\chi$ a free scalar of $\Delta=1$ and $f\equiv f^{(2)}$ a free Maxwell field strength of $\Delta=2$. The terms $f_\pi\,d\chi$ and $c_B\star f$ are present precisely when the corresponding symmetries are spontaneously broken, with $\chi$ and the photon as their respective Goldstone bosons~\cite{Gaiotto:2014kfa,Hofman:2018lfz}. The last term in each current is an improvement of higher scaling dimension and does not contribute to the charge.

As in \cref{subsec:top-ops}, we choose the duality frame in which $j_B^{(2)}$ is a magnetic current and normalize $f$ so that the minimal magnetic flux is $2\pi$. Then $2\pi c_B=k$ is the $U(1)^{(1)}_B$ charge of a unit of flux, an integer. In this subsection we only need $c_B\neq0$.

\textit{Decoupling.} A primary that saturates a free-field unitarity bound obeys a free equation of motion and generates a decoupled sector of the CFT~\cite{Weinberg:2012cd}. Thus, if $U(1)_B^{(1)}$ is spontaneously broken,
\begin{equation}\label{eq:CDI-factor}
\CFTIR=(\text{free Maxwell theory of }f)\otimes(\text{matter CFT})\,,
\end{equation}
where ``matter'' denotes everything that is not built from $f$. Every local operator is a sum of products of Maxwell and
matter operators, and correlators of such products factorize. The same applies to the free scalar $\chi$, which
belongs to the matter sector.

\paragraph{Step 2: a selection rule from charge conjugation of the photon.} Since the Maxwell sector is decoupled, the
transformation
\begin{equation}
C_f:\ f\mapsto-f ,
\end{equation}
acting trivially on the matter sector, is an exact $\Z_2$ symmetry of $\CFTIR$. It follows that correlators with an odd number of factors of $f$ vanish. Let us apply this selection rule to the three insertions on the left-hand side of \eqref{eq:2group-ward}, using the decomposition \eqref{eq:CDI-decomp}.
\begin{itemize}
\item \textit{The insertion at $z$.} The leading term of $j_B^{(2)}(z)$ is $c_B\star f(z)$, which is $C_f$-odd. The
improvement term $\star dY^{(1)}$ has higher scaling dimension, so its contributions fall off faster at large $|y-z|$. We take $z$ far from both $x$ and $y$  and drop it.
\item \textit{The insertion at $x$.} The divergence annihilates the improvement term, so
$d\star j_A^{(1)}=d\star j_P^{(1)}+f_\pi\,d\star d\chi$. Both terms are $C_f$-even. For $\chi$ this is clear, since
$\Delta(\chi)=1<\Delta(f)=2$. For $j_P^{(1)}$, a $C_f$-odd part would be a matter operator times $f$, or the identity
times a derivative of $f$, with total scaling dimension~3. In the first case the matter operator has $\Delta=1$, so it is a
free scalar, and the product is a 2-form rather than a vector. In the second case the only vectors, $\partial^\nu
f_{\mu\nu}$ and $\partial^\nu\tilde f_{\mu\nu}$, vanish by the equations of motion.
\item \textit{The insertion at $y$.} Hence to get a non-vanishing contribution, the insertion at $y$ must be $C_f$-odd. By the previous point the only
$C_f$-odd piece of $j_A^{(1)}$ is the odd part of the improvement term. Its lowest-dimension form is
$U^{(2)}_-=\cO\,f+\dots$, with $\cO$ a matter scalar, and by the Bianchi identity $\star dU_-^{(2)}=\star(d\cO\wedge f)+\dots$.
\end{itemize}
The correlator splits into a matter factor and a Maxwell factor. Contracting $f(y)$ with
$f(z)$, the Ward identity \eqref{eq:2group-ward} becomes, schematically,
\begin{equation}\label{eq:CDI-fact}
\partial_x^\mu\Big\langle \big(j^P_\mu+f_\pi\,\partial_\mu\chi\big)(x)\,\partial^\lambda\cO(y)\Big\rangle\big\langle\tilde f_{\nu\lambda}(y)\,\tilde f_{\rho\sigma}(z)\big\rangle=\frac{\hat\kappa_A\,c_B}{2\pi}\,\partial_x^\lambda\delta^{(4)}(x-y)\,\big\langle\tilde f_{\nu\lambda}(y)\,\tilde f_{\rho\sigma}(z)\big\rangle\,,
\end{equation}
where on the right-hand side we kept only the leading contribution of $j_B^{(2)}(y)$ and $j_B^{(2)}(z)$ at large $|y-z|$. The Maxwell two-point function is the same on both sides. Hence the divergence of the matter two-point function must reproduce the contact term
\begin{equation}\label{eq:CDI-contact}
\partial_x^\mu\Big\langle\big(j^P_\mu+f_\pi\,\partial_\mu\chi\big)(x)\,\partial^\lambda\cO(y)\Big\rangle=\frac{\hat\kappa_A\,c_B}{2\pi}\,\partial_x^\lambda\delta^{(4)}(x-y)\,.
\end{equation}

\paragraph{Step 3: only a Goldstone boson produces the contact term.} It remains to determine which of the two terms in \eqref{eq:CDI-contact} can produce the required contact term.
\begin{itemize}
\item \textit{The primary current.} For $j_P^{(1)}$ to contribute, we would need
\begin{equation}
\partial_x^\mu\big\langle j^P_\mu(x)\,\cO(y)\big\rangle\supset a\,\delta^{(4)}(x-y)\,,
\end{equation}
since the derivative at $y$ would then produce the required $\partial^\lambda\delta^{(4)}(x-y)$. Integrating $x$ over a small ball around $y$, we find that $a$ is proportional to $\vev{[Q_P,\cO(y)]}$, where $Q_P$ is the charge of $j_P^{(1)}$. Since $j_P^{(1)}$ has scaling dimension~3, its charge commutes with dilatations, $[D,Q_P]=(\Delta-3)\,Q_P=0$. Hence $[Q_P,\cO]$ has the same scaling dimension as $\cO$. In a unitary CFT only the identity, of scaling dimension zero, has an expectation value. So $\vev{[Q_P,\cO]}\neq0$ would require $\cO$ to have a component along the identity, which commutes with $Q_P$. Hence $a=0$.
\item \textit{The Goldstone boson.} For a free scalar,
\begin{equation}
\big\langle\chi(x)\,\chi(y)\big\rangle=\frac{1}{4\pi^2|x-y|^2}\,,\qquad \partial_x^2\,\big\langle\chi(x)\,\chi(y)\big\rangle=-\delta^{(4)}(x-y)\,.
\end{equation}
Operators in different conformal multiplets have vanishing two-point functions, so only the component of $\cO$ along $\chi$ matters. Writing $\cO=c\,\chi+\dots$,
\begin{equation}
\partial_x^\mu\big\langle f_\pi\,\partial_\mu\chi(x)\,\partial^\lambda\cO(y)\big\rangle=f_\pi\,c\,\partial_x^\lambda\delta^{(4)}(x-y)\,,
\end{equation}
which is exactly the structure required in \eqref{eq:CDI-contact}. The argument of the previous item does not apply here: $f_\pi\,d\chi$ has scaling dimension~2 instead of~3.
\end{itemize}
Now suppose that $U(1)^{(0)}_A$ is unbroken. Then the Goldstone term is absent and the left-hand side of \eqref{eq:CDI-fact} vanishes. The right-hand side does not, since $\hat\kappa_A\neq0$, $c_B\neq0$ and $\langle\tilde f\tilde f\rangle\neq0$. This contradiction proves Theorem~\ref{thm:CDI}: the Goldstone term must be present, and $U(1)^{(0)}_A$ is spontaneously broken.

The argument also shows how the Ward identity is satisfied in the broken phase. Besides the Goldstone term, the current must contain the $C_f$-odd improvement term $U^{(2)}_-=c\,\chi f$, i.e.\ $\cO$ is the Goldstone boson itself. Matching \eqref{eq:CDI-contact} gives $f_\pi\,c=\hat\kappa_A c_B/2\pi$, up to a convention-dependent sign. When $j_A^{(1)}$ is coupled to a background gauge field $A$, the improvement term gives the interaction $c\,\chi\,F_A\wedge f$. Its variation under a background gauge transformation, which shifts $\chi$, is compensated by the 2-group shift of the background of $U(1)^{(1)}_B$. Thus a free photon in the infrared is compatible with the 2-group symmetry only if it comes with a Goldstone boson. Together they realize the 2-group non-linearly.


\subsubsection{ABJ-like symmetries}
\label{subsec:current}

We now adapt the argument to the ABJ-like symmetry introduced at the beginning of this section. The starting point is \cref{eq:abj}, which we repeat here for convenience,
\begin{equation}\label{eq:ABJ-ca}
d\star j_A^{(1)}=\frac{K}{2}\,\star j_m^{(2)}\wedge\star j_m^{(2)}\,.
\end{equation}
It is an exact operator equation that involves only the currents, so it holds along the entire RG flow and, in particular, in the deep infrared. In this subsection we say that the chiral symmetry is spontaneously broken if the operator of $\CFTIR$ to which $j_A^{(1)}$ flows contains a Goldstone term $f_\varphi\,d\varphi$, with $\varphi$ a free scalar, as for $U(1)^{(0)}_A$ in \cref{eq:CDI-decomp}. Below we study the consequences of this breaking for the vacuum realization of the non-invertible defects $D_u$.

The proof of \cref{thm:CDI} does not carry over directly, because $j_A^{(1)}$ is not conserved. Each of the three steps of \cref{subsec:abj-2group} is affected. The decomposition of Step~1 holds for conserved currents only, and hence not for $j_A^{(1)}$. In Step~2, the correlator to consider is $\langle j_A^{(1)}\,j_m^{(2)}\,j_m^{(2)}\rangle$, which contains two $C_f$-odd insertions instead of one, so there is no selection rule. In Step~3, by \cref{eq:ABJ-ca} the divergence of this correlator is non-zero at separated points, rather than a contact term. Moreover, as we will see, \cref{eq:ABJ-ca} cannot be realized within $\CFTIR$ itself, unlike the 2-group Ward identity: its right-hand side arises only from the irrelevant deformations.

\paragraph{Step 1: the infrared.} Suppose $U(1)^{(1)}_m$ is spontaneously broken to $\ZZ_k$, as in \cref{def:Zk}. Since $j_m^{(2)}$ is conserved, Step~1 of \cref{subsec:abj-2group} applies to it. With the normalization of \cref{eq:top-IR},
\begin{equation}\label{eq:Jm-IR}
\star j_m^{(2)}\;\xrightarrow{\;\text{RG}\;}\;\frac{k}{2\pi}\,f+dY^{(1)}\,,
\end{equation}
where $f$ is the field strength of a free photon with coupling $e_\IR\neq0$ and $dY^{(1)}$ is an improvement term. As in \cref{eq:CDI-factor}, the photon generates a decoupled sector, so $\CFTIR$ is the product of the free Maxwell theory of $f$ and a matter CFT. The matter CFT contains no massless charged fields: as in massless QED$_4$ (\cref{subsec:ssb}), these would drive the gauge coupling logarithmically to zero, and $U(1)^{(1)}_m$ would not be spontaneously broken. Hence the two sectors are coupled only through irrelevant operators, and the infrared theory is
\begin{equation}\label{eq:SIR}
S_\IR=S_{\CFTIR}+S_{\mathrm{int}}\,,\qquad S_{\mathrm{int}}\equiv\sum_i\lambda_i\int d^4x\,\Phi_i\,,\qquad \Delta_i\equiv\Delta(\Phi_i)>4\,.
\end{equation}
 Marginal couplings, such as $e_\IR$ and $\theta_\IR$, are part of $S_{\CFTIR}$. We now evaluate \cref{eq:ABJ-ca} in the infrared. Since $\star j_m^{(2)}$ is closed and has integer charges, the same holds for the composite operator $\star j_m^{(2)}\wedge\star j_m^{(2)}$.\footnote{On a closed four-manifold $X$, a closed two-form with integer periods represents a class $c\in H^2(X,\ZZ)$. By de Rham's theorem, its square represents the cup product $c\cup c\in H^4(X,\ZZ)\cong\ZZ$. Hence $\int_X\star j_m^{(2)}\wedge\star j_m^{(2)}$ is an integer, fixed by the charges of $j_m^{(2)}$.} It is therefore preserved along the RG flow. By \cref{eq:Jm-IR}, in the infrared these charges are those of $kf/2\pi$, so the infrared image of $\star j_m^{(2)}\wedge\star j_m^{(2)}$ and $\frac{k^2}{4\pi^2}f\wedge f$ have the same integral on every closed four-manifold. Hence they differ by an exact term,
\begin{equation}\label{eq:comp-IR}
\star j_m^{(2)}\wedge\star j_m^{(2)}\;\xrightarrow{\;\text{RG}\;}\;\frac{k^2}{4\pi^2}\,f\wedge f+d\star V^{(1)}\,,
\end{equation}
with $V^{(1)}$ a gauge-invariant local operator. The terms containing $Y^{(1)}$ in the square of \cref{eq:Jm-IR} are of this form, since $df=0$. We absorb the exact term into a redefinition of the current, $j_A^{(1)}\to j_A^{(1)}-\frac{K}{2}V^{(1)}$. The reader need not worry, $j_A^{(1)}$ is not conserved and the symmetry operators $D_u$ are invariant under this redefinition. For the redefined current, which we keep calling $j_A^{(1)}$, the ABJ equation in the infrared is
\begin{equation}\label{eq:ABJ-IR}
d\star j_A^{(1)}=\frac{K_\IR}{8\pi^2}\,f\wedge f\,,\qquad K_\IR\equiv Kk^2\,.
\end{equation}

\paragraph{Step 2: the Goldstone boson.} We first show that \cref{eq:ABJ-IR} cannot be realized within $\CFTIR$ itself.

\begin{lemma}\label{lem:noCFT}
In $\CFTIR$ there is no gauge-invariant local operator $W^{(1)}$ such that $d\star W^{(1)}=f\wedge f$.
\end{lemma}

\begin{proof}
The operator $f\wedge f$ has scaling dimension $\Delta=4$ and is even under charge conjugation of the photon, $f\mapsto-f$. Acting on it with a special conformal generator would give a charge-conjugation-even operator of scaling dimension $\Delta=3$ in the Maxwell sector. However, the only operators of this dimension in the Maxwell sector are $\partial_\rho f_{\mu\nu}$, which are odd. Hence $f\wedge f$ is a conformal primary. Moreover, it is non-zero, since its two-point function is proportional to $e_\IR^4\neq0$. On the other hand, $d\star W^{(1)}$ is a sum of descendants, which are orthogonal to conformal primaries.
\end{proof}

Let $\Lambda$ be the scale below which the infrared description \cref{eq:SIR} applies. We expand the (non-conserved) current in operators of $\CFTIR$,
\begin{equation}\label{eq:JA-expansion}
j_A^{(1)}=\sum_\Delta\Lambda^{3-\Delta}\,j_\Delta^{(1)}\,,
\end{equation}
where $j_\Delta^{(1)}$ collects all contributions of scaling dimension $\Delta$. Let $\Delta_{\min}$ be the lowest scaling dimension appearing in \cref{eq:JA-expansion}. We evaluate the divergence of the current inside correlation functions, expanding in powers of the couplings $\lambda_i$ in \cref{eq:SIR}. Since all the deformations are irrelevant, each insertion of $\Phi_i$ brings a negative power of $\Lambda$, namely $\lambda_i\sim\Lambda^{4-\Delta(\Phi_i)}$. Thus the highest power of $\Lambda$ in \cref{eq:JA-expansion}, $\Lambda^{3-\Delta_{\min}}$, can only arise from the term with $\Delta=\Delta_{\min}$ and no insertions of the deformation. Hence its coefficient in the divergence of the current is simply $d\star j_{\Delta_{\min}}^{(1)}$ evaluated in $\CFTIR$.

We now compare with \cref{eq:ABJ-IR}, whose right-hand side is of order $\Lambda^0$. If $\Delta_{\min}>3$, the left-hand side is suppressed by negative powers of $\Lambda$ and cannot reproduce the right-hand side . If $\Delta_{\min}=3$, at order $\Lambda^0$ we would have
\begin{equation}
d\star j_3^{(1)}=\frac{K_\IR}{8\pi^2}\,f\wedge f
\end{equation}
in $\CFTIR$, in contradiction with \cref{lem:noCFT}. Hence $\Delta_{\min}<3$. Moreover, since the right-hand side of \cref{eq:ABJ-IR} contains no positive powers of $\Lambda$, at order $\Lambda^{3-\Delta_{\min}}$ we must have
\begin{equation}\label{eq:JA-conservation}
d\star j_{\Delta_{\min}}^{(1)}=0
\end{equation}
in $\CFTIR$.

We have thus shown that $j_A^{(1)}$ contains a conserved operator of scaling dimension $\Delta<3$. By Step~1 of \cref{subsec:abj-2group}, the only possibility is $d\varphi$, with $\varphi$ a free scalar of scaling dimension $\Delta=1$. Hence
\begin{equation}\label{eq:JA-Goldstone}
j_A^{(1)}=f_\varphi\,d\varphi+\dots\,,\qquad f_\varphi\neq0\,,
\end{equation}
and the chiral symmetry is spontaneously broken.

\paragraph{Step 3: the coupling to the photon.}  Normalize $\varphi$ canonically.  For the Goldstone term in \cref{eq:JA-Goldstone}, the conservation equation \cref{eq:JA-conservation} reduces to the massless Klein--Gordon equation $d\star d\varphi=0$. In the deformed theory this equation becomes $d\star d\varphi=\delta S_{\mathrm{int}}/\delta\varphi$. Using this, and \cref{eq:JA-expansion,eq:JA-Goldstone}, \cref{eq:ABJ-IR} becomes
\begin{equation}\label{eq:recomb}
f_\varphi\,\frac{\delta S_{\mathrm{int}}}{\delta\varphi}+\sum_{\Delta>2}\Lambda^{3-\Delta}\,d\star j_\Delta^{(1)}=\frac{K_\IR}{8\pi^2}\,f\wedge f\,.
\end{equation}
Since $f_\varphi\sim\Lambda$, a deformation $\Phi_i$ containing $\varphi$ contributes to the first term at order $f_\varphi\lambda_i\sim\Lambda^{5-\Delta_i}$, where $\Delta_i=\Delta(\Phi_i)$. We now ask which terms on the left-hand side of \cref{eq:recomb} can reproduce $f\wedge f$ at order $\Lambda^0$. As in Step~2, each insertion of the deformation lowers the power of $\Lambda$. Hence terms carrying positive powers of $\Lambda$ could also contribute at order $\Lambda^0$ through further insertions of the deformation. We first rule out such terms, which can arise in two ways.
\begin{itemize}
\item \textit{Deformations with $4<\Delta_i<5$.} Since $\varphi$ is free and decoupled in $\CFTIR$, any deformation involving $\varphi$ can be written as a sum of products of $\varphi$ and its derivatives with operators of the remaining CFT. Up to integration by parts, there are two types of terms with $4<\Delta_i<5$,
\begin{equation}
\varphi^n\cO\,,\qquad \partial_\mu\varphi\,V^\mu\,,
\end{equation}
where $\cO$ is a primary independent of $\varphi$. We now show that terms of the second type can be eliminated. Since $\partial_\mu\varphi$ has scaling dimension~2, the deformation $\partial_\mu\varphi\,V^\mu$ has dimension $\Delta_i=2+\Delta_V$. Hence $4<\Delta_i<5$ implies $2<\Delta_V<3$. Since the unitarity bound for vector primaries is $\Delta\geq3$, $V^\mu$ must be a descendant. The only possibility is $V^\mu=\partial^\mu S$ for some scalar $S$, since all other vector descendants have scaling dimension at least three. Hence, up to total derivatives
\begin{equation}
\int d^4x\,\partial_\mu\varphi\,V^\mu=-\int d^4x\,S\,\partial^2\varphi\,.
\end{equation}
This term can be eliminated by a field redefinition.\footnote{We redefine $\varphi=\varphi'-\lambda_i S$. The cross term from the kinetic term of $\varphi$ then cancels the deformation, leaving $\frac12(\partial\varphi')^2-\frac12\lambda_i^2(\partial S)^2$. We retain all interactions generated by this field redefinition. In the current, the same redefinition gives $f_\varphi\,d\varphi=f_\varphi\,d\varphi'-\lambda_i f_\varphi\,dS$. Since $dS$ has scaling dimension $2<\Delta_S+1<3$, its contribution is accounted for in the next item.} We are thus left with deformations of the form $\varphi^n\cO$. Differentiating with respect to $\varphi$ gives $n\varphi^{n-1}\cO$, which is a conformal primary since $\varphi^{n-1}$ and $\cO$ are primaries belonging to decoupled sectors of $\CFTIR$.
\item \textit{Currents with $2<\Delta<3$.} Consider a component $j_\Delta^{(1)}$ of the current in \cref{eq:JA-expansion} with $2<\Delta<3$. The same argument as for $V^\mu$ above shows that $j_\Delta^{(1)}=dS$, where $S$ is a scalar primary of scaling dimension $\Delta_S=\Delta-1$. Its divergence $\partial^2 S$ is a level-two descendant of $S$. As explained in Step~1 of \cref{subsec:abj-2group}, this descendant can vanish only if $S$ is a free scalar of scaling dimension $\Delta_S=1$. Since $1<\Delta_S<2$, the divergence is a non-zero descendant.
\end{itemize}
As in the derivation of \cref{eq:JA-conservation}, the coefficient of the highest positive power of $\Lambda$ in \cref{eq:recomb} must vanish in $\CFTIR$. Since primaries and descendants are orthogonal, the two contributions just discussed must vanish separately. This is possible only if no deformation with $4<\Delta_i<5$ depends on $\varphi$ and $S=0$. Hence no positive powers of $\Lambda$ can occur. At order $\Lambda^0$ only the deformations of dimension five and $d\star j_3^{(1)}$ can contribute. By \cref{lem:noCFT}, the latter has no component along the primary $f\wedge f$. Varying a derivative of $\varphi$ also gives a descendant after integration by parts. Hence $f\wedge f$ can only come from varying $\varphi\,f\wedge f$. Matching coefficients in \cref{eq:recomb} gives
\begin{equation}\label{eq:axion-linear}
S_\IR\supset\frac{K_\IR}{8\pi^2f_\varphi}\int\varphi\,f\wedge f\,.
\end{equation}

\paragraph{Step 4: global features.} So far we have worked in a neighborhood of a given vacuum. We now show that the Goldstone boson $\varphi$ is a compact scalar and relate its period to the unbroken chiral symmetry. The quantization of the axion--photon coupling then constrains the possible patterns of spontaneous symmetry breaking.

\begin{theorem}\label{thm:current}
If $U(1)^{(1)}_m$ is spontaneously broken to $\ZZ_k$, then the non-invertible chiral symmetry is spontaneously broken to, at most, a possibly non-invertible $\ZZ_q$ symmetry, for some positive integer $q$.\footnote{Here $\ZZ_q$ refers to the action on local operators. The defect $D_{K/q}$ acts on a local operator of chiral charge $a$ by multiplication by $e^{2\pi ia/q}$, but is invertible only if $q$ divides $K$.} The corresponding Goldstone boson $\vartheta\sim\vartheta+2\pi$ shifts by $q\alpha$ under a chiral rotation by $\alpha$ and couples to the photon as
\begin{equation}\label{eq:axion-coupling}
S_\IR\supset\frac{\ell}{8\pi^2}\int\vartheta\,f\wedge f\,,\qquad \ell q=K_\IR=Kk^2\,,\qquad \ell\in\ZZ\,.
\end{equation}
Every $D_u$ with $uk^2/\ell\notin\ZZ$ is spontaneously broken. In particular, this holds whenever $uk^2\notin\ZZ$.
\end{theorem}

\begin{proof}
By \cref{eq:JA-Goldstone}, the chiral charge $Q_A$ contains the term $f_\varphi\int d^3x\,\partial_0\varphi$. Hence a chiral rotation by an angle $\alpha$ acts on the Goldstone boson as\footnote{The canonical commutation relations give $i[\int d^3x\,\partial_0\varphi,\varphi]=1$, so an infinitesimal rotation shifts $\varphi$ by $f_\varphi\,\delta\alpha$ at the chosen vacuum. We choose the coordinate along the vacuum orbit in which equal rotations correspond to equal shifts.}
\begin{equation}
\varphi\;\longrightarrow\;\varphi+f_\varphi\,\alpha\,.
\end{equation}
Since all chiral charges are integers, a $2\pi$ rotation preserves the vacuum by \cref{eq:abj-local}. The smallest positive angle that preserves the vacuum is therefore $2\pi/q$ for some $q\in\ZZ_{>0}$. It follows that $\varphi$ has period $2\pi f_\varphi/q$. We thus introduce the $2\pi$-periodic Goldstone field
\begin{equation}
\vartheta\equiv\frac{q}{f_\varphi}\,\varphi\,,\qquad \vartheta\;\longrightarrow\;\vartheta+q\alpha\,.
\end{equation}

Since \cref{eq:axion-linear} holds around every vacuum on the circle, the axion--photon coupling in this normalization is
\begin{equation}
S_\IR\supset\frac{K_\IR}{8\pi^2 q}\int\vartheta\,f\wedge f\,.
\end{equation}
Invariance of the path integral under $\vartheta\to\vartheta+2\pi$ requires $\ell\equiv K_\IR/q\in\ZZ$, which gives \cref{eq:axion-coupling}.\footnote{We are assuming here a spin manifold, where
$\frac{1}{8\pi^2}\int f\wedge f\in\ZZ$.} Finally, $D_u$ shifts $\vartheta$ by $2\pi uq/K=2\pi uk^2/\ell$. It can therefore preserve the vacuum only if $uk^2/\ell\in\ZZ$, which implies $uk^2\in\ZZ$. This recovers \cref{thm:top}.
\end{proof}

The appearance of axion--Maxwell theory in the infrared is familiar from RG flows in which the non-invertible chiral symmetry is spontaneously broken. The axion is, for instance, the neutral pion in massless two-flavor QCD coupled to electromagnetism~\cite{Choi:2022jqy,GarciaEtxebarria:2022jky}, or the phase of a scalar condensate in the Peccei--Quinn model discussed in~\cite{Cordova:2022ieu}. In both cases, once the transformation of the Goldstone boson under chiral rotations is known, matching the ABJ equation fixes its coupling to the photon. More generally, axion--Maxwell theory has been derived from the SymTFT as the effective theory of the spontaneously broken non-invertible chiral symmetry~\cite{Antinucci:2024bcm,Arbalestrier:2025poq,Bonetti:2025dvm}.

The point of \cref{thm:current} is that chiral symmetry breaking itself follows from the spontaneous breaking of the magnetic one-form symmetry.\footnote{A related observation was made in~\cite{Benedetti:2023owa}, where it was argued that the action of chiral rotations on 't~Hooft lines that survive in the infrared requires massless excitations in addition to the photon, either fermions or Goldstone bosons.} For a weakly coupled photon this is the expected outcome of 't~Hooft anomaly matching before the photon is made dynamical~\cite{tHooft:1979rat}. The anomaly is matched by massless charged particles, by a charged condensate or by a Goldstone boson of the chiral symmetry, and only the last option is compatible with a spontaneously broken $U(1)^{(1)}_m$. Our arguments rely neither on weak coupling nor on a Lagrangian description of the ultraviolet. Under the assumptions of this section, whenever $U(1)^{(1)}_m$ is spontaneously broken to a discrete remnant, the infrared theory necessarily contains an axion--Maxwell sector. Moreover, \cref{eq:axion-coupling} relates its coupling to the unbroken subgroups of both symmetries.

\subsection{Examples}
\label{sec:examples}

We now illustrate \cref{thm:top,thm:current} in examples. We begin with the two familiar flows to axion--Maxwell theory mentioned at the end of \cref{sec:gapless}. In QED, $U(1)^{(1)}_m$ is unbroken as long as the fermions are massless, and our results impose no constraint. It is completely broken once a neutral scalar condenses and gives them a mass. In QCD coupled to electromagnetism, the breaking of $U(1)^{(1)}_m$ implies a massless neutral Goldstone boson coupled to $f\wedge f$, the neutral pion, with no further assumption about the strong dynamics. We then construct a model in which $U(1)^{(1)}_m$ is broken to $\ZZ_2$ and a non-invertible defect remains unbroken. Not every defect allowed by \cref{thm:top} does: which ones survive depends on $\ell$, as in \cref{thm:current}. In the last two examples the magnetic symmetry does not come from a fundamental abelian gauge field. On the Coulomb branch of $\mathcal{N}=2$ $SU(2)$ super Yang--Mills, $U(1)^{(1)}_m$ and the defects $D_u$ are emergent, and the conclusions of \cref{thm:current} hold up to instanton corrections. In the $\mathbb{CP}^{N-1}$ sigma model, $U(1)^{(1)}_m$ is exact although the theory has no gauge field, and it is spontaneously broken in only one of its phases.

\paragraph{QED$_4$.} Consider QED with $N_f$ massless Dirac fermions of charges $Q_i$, for which $K=2\sum_iQ_i^2$. As recalled in \cref{subsec:ssb}, the theory is infrared free, $e\to0$, so $U(1)^{(1)}_m$ is not spontaneously broken. Our results then impose no constraint, and indeed the $D_u$ are unbroken. To break $U(1)^{(1)}_m$ while keeping the $D_u$ as symmetries, we add a gauge-neutral scalar $\Phi$ of axial charge $2$, with Yukawa couplings $\Phi\,\bar\psi_{i,L}\psi_{i,R}+\text{h.c.}$ If $\vev{\Phi}\neq0$, the fermions are gapped, the running of $e$ stops at $e_\IR\neq0$, and $U(1)^{(1)}_m$ is spontaneously broken. All 't~Hooft lines obey a perimeter law, so the breaking is complete, $k=1$ in \cref{def:Zk}. \Cref{thm:top,thm:current} then predict that every non-invertible $D_u$ is spontaneously broken and that the infrared contains a Goldstone boson with $\ell q=K$. This is what happens: the infrared is axion--Maxwell theory with $\vartheta=\arg\Phi$, $q=2$ and $\ell=\sum_iQ_i^2$. The unbroken $\ZZ_q=\ZZ_2$ of \cref{thm:current} is fermion parity, which is invertible since $q$ divides $K$. 

\paragraph{QCD and the neutral pion.} Consider massless two-flavor QCD coupled to electromagnetism, with the photon normalized so that $Q_u=2$ and $Q_d=-1$.\footnote{In the conventional normalization the charges are $\frac23$ and $-\frac13$, and the field strength is $3f$. We ignore the finer flux quantization allowed by the gauge group $(SU(3)\times U(1))/\ZZ_3$.} The chiral rotation $u\mapsto e^{i\alpha\gamma_5}u$, $d\mapsto e^{-i\alpha\gamma_5}d$ has no anomaly with $SU(3)$, but has an ABJ anomaly with the photon, with $K=2N_c(Q_u^2-Q_d^2)=18$, so it gives non-invertible defects $D_u$~\cite{Choi:2022jqy}. Below the QCD scale all charged particles are massive, so $e_\IR\neq0$ and $U(1)^{(1)}_m$ is completely broken. The infrared is axion--Maxwell theory with $\vartheta=\pi^0/f_\pi$, $q=2$ and $\ell=9$, in agreement with $\ell q=K$. The coupling is $\frac{9}{8\pi^2f_\pi}\,\pi^0f\wedge f$, which in the conventional normalization of the photon is the familiar one responsible for $\pi^0\to\gamma\gamma$.

Unlike in the previous example, the chiral symmetry is broken by strongly coupled dynamics, and its breaking is usually an input: in~\cite{Choi:2022jqy} the pion Lagrangian is assumed, and the non-invertible symmetry fixes the coupling of $\pi^0$ to photons. With \cref{thm:current} the logic is reversed. The only input is that $U(1)^{(1)}_m$ is completely broken. It follows that the chiral rotation is spontaneously broken and that the infrared contains a massless neutral Goldstone boson coupled to $f\wedge f$ with $\ell q=K$.

\paragraph{Partial breaking.} If $U(1)^{(1)}_m$ is broken to $\ZZ_k$ with $k=2$, \cref{thm:top} allows $D_{1/4}$, $D_{1/2}$ and $D_{3/4}$ to survive. By \cref{thm:current}, $D_u$ shifts the Goldstone boson by $2\pi\cdot4u/\ell$, so it can survive only if $4u/\ell\in\ZZ$. Which defects survive therefore depends on $\ell$.

A weakly coupled model with $\ell=2$ is a $U(1)_a\times U(1)_b$ gauge theory with the left-handed Weyl fermions of \cref{tab:M2}, a Higgs field $\phi$ of gauge charges $(1,-2)$, and two gauge-neutral scalars $\Phi_1$, $\Phi_2$ of axial charges $-2$ and $6$. The charges allow only the Yukawa couplings listed in the table and, in the potential, the term $\Phi_2\,\Phi_1^{\,3}+\text{h.c.}$ Since $\sum rQ_a^2=1$ and $\sum rQ_aQ_b=\sum rQ_b^2=0$, the axial rotation has an ABJ anomaly with $U(1)_a$ only, with $K=1$, and $U(1)^{(1)}_m$ is the magnetic symmetry of $U(1)_a$.

When the scalars condense, $\phi$ leaves the photon with $F_a=2f$ and $F_b=f$, so $k=2$, and a fermion of charges $(Q_a,Q_b)$ has infrared charge $2Q_a+Q_b$. The fermions $\chi_{1,2,3}$ are gapped, and $\chi_4,\tilde\chi_4$ stay massless but are neutral under the infrared photon. The term $\Phi_2\Phi_1^{\,3}$ locks the phases of the neutral scalars, $\arg\Phi_2=-3\arg\Phi_1$ up to a constant, so one Goldstone boson remains, $\vartheta=-\arg\Phi_1$, with $q=2$. The masses of the three pairs then carry the phases $e^{-i\vartheta}$, $e^{i\vartheta}$ and $e^{3i\vartheta}$. Removing a phase $e^{i\eta}$ from the mass of a pair of infrared charge $Q$ requires a chiral rotation, which by the anomaly generates $-\eta\,Q^2\,\frac{1}{8\pi^2}f\wedge f$. Summing over the pairs gives
\begin{equation}\label{eq:M2-ell}
\ell=3^2-2^2-3\cdot1^2=2\,,
\end{equation}
in agreement with $\ell q=Kk^2=4$. Hence $D_{1/2}$ survives, acting in the infrared as $\chi_4\mapsto-\chi_4$, while $D_{1/4}$ and $D_{3/4}$ are broken. This is our only example with $k\neq1$. It shows that a non-invertible defect can remain unbroken when $U(1)^{(1)}_m$ is only partially broken, and that not all those allowed by \cref{thm:top} do.

\begin{table}[t]
\centering
\begin{tabular}{lcccc}
\toprule
 & $(Q_a,Q_b)$ & $r$ & Yukawa coupling & infrared charge \\
\midrule
$\chi_1,\tilde\chi_1$ & $\pm(1,1)$ & $1,\,1$ & $\Phi_1\,\chi_1\tilde\chi_1$ & $\pm3$\\
$\chi_2,\tilde\chi_2$ & $\pm(1,0)$ & $-1,\,-1$ & $\Phi_1^*\,\chi_2\tilde\chi_2$ & $\pm2$\\
$\chi_3,\tilde\chi_3$ & $\pm(0,1)$ & $-3,\,-3$ & $\Phi_2\,\chi_3\tilde\chi_3$ & $\pm1$\\
$\chi_4,\tilde\chi_4$ & $\pm(1,-2)$ & $1,\,0$ & --- & $0$\\
\bottomrule
\end{tabular}
\caption{Weyl fermions of the model with $k=2$: gauge charges, axial charges $r$, the Yukawa coupling that gives them a mass, and their charge under the infrared photon.}
\label{tab:M2}
\end{table}

\paragraph{Emergent magnetic symmetry: $\mathcal N=2$ $SU(2)$ super Yang--Mills.} In the previous examples $U(1)^{(1)}_m$ is a symmetry of the full theory. On the Coulomb branch of $\mathcal N=2$ $SU(2)$ super Yang--Mills it is emergent instead. $SU(2)$ has no magnetic one-form symmetry, and $U(1)^{(1)}_m$ appears only at energies below the masses of the $W$-bosons and of the 't~Hooft--Polyakov monopoles, after $SU(2)$ is broken to $U(1)$. At generic points of the Coulomb branch it is spontaneously broken, since the photon is free with $e_\IR\neq0$. Perturbatively, the $R$-symmetry has an ABJ anomaly with the infrared photon, so the infrared theory has defects $D_u$, and \cref{thm:current} predicts a Goldstone boson with a coupling to $f\wedge f$ linear in it. This is what happens at one loop: the Goldstone boson is $\arg a^2$, with $q=4$ since $a\sim-a$ under the Weyl group, and $\theta_{\rm eff}$ is linear in it~\cite{Seiberg:1994rs}. Non-perturbatively, however, the $R$-symmetry is broken explicitly to $\ZZ_8$ by $SU(2)$ instantons, and the $D_u$ are only emergent. Correspondingly, the instanton corrections, suppressed by $(\Lambda/a)^4$, make $\theta_{\rm eff}$ a non-linear function of $\arg a^2$~\cite{Seiberg:1994rs}, which \cref{thm:current} forbids for exact $D_u$. This is an instance of a general mechanism: when the photon is embedded in a non-abelian gauge group, dynamical monopoles break the magnetic one-form symmetry, and the selection rules of the $D_u$ are violated by effects of order $e^{-8\pi^2/g^2}$~\cite{Cordova:2022ieu}. This example shows that \cref{thm:current} remains useful when the symmetries are not exact: its conclusions hold up to corrections of the order of the explicit breaking of the $D_u$.

\paragraph{An emergent photon from a sigma model.} In all the examples so far the photon is already present in the ultraviolet, as a fundamental gauge field or a component of one. Our last example is a theory with an exact $U(1)^{(1)}_m$ and no gauge field. The $U(1)^{(1)}_m$ symmetry is broken dynamically, and the photon appears only at low energies, as its Goldstone boson. Consider the four-dimensional $\mathbb{CP}^{N-1}$ sigma model, with scalars $z\in\mathbb C^N$ of fixed norm identified under $z\to e^{i\varphi(x)}z$. The connection $a\propto-i\,\bar z\cdot dz$ is a composite of $z$, not an independent field, and $\star j_m^{(2)}=da/2\pi$, the pullback of the K\"ahler form of $\mathbb{CP}^{N-1}$, is closed and has integer periods. It is the current of an exact $U(1)^{(1)}_m$. The charged line operators are hedgehogs, around which $z$ winds, and they play the role of 't~Hooft lines.\footnote{A lattice regularization generally allows dynamical hedgehogs, which break $U(1)^{(1)}_m$ explicitly and, with it, the $D_u$, as in~\cite{Cordova:2022ieu}. The symmetry is exact in the continuum sigma model, or in a completion that does not contain hedgehogs.} As in the QED example, we add $N_f$ Dirac fermions of charge $Q$ under $a$ and a neutral scalar $\Phi$ of axial charge $2$, whose expectation value gives them a mass. The axial current then obeys \cref{eq:abj} with $K=2N_fQ^2$, so the theory has the defects $D_u$.

At large $N$ the model has two phases. In the ordered phase $z$ condenses. The infrared contains only Goldstone bosons, of which $a$ is a composite, and hedgehogs are confined. There is no photon, $U(1)^{(1)}_m$ is unbroken, and our results impose no constraint. In the disordered phase $z$ is gapped, and integrating it out generates a Maxwell term for $a$: the connection becomes a dynamical photon, as in the two-dimensional model~\cite{DAdda:1978vbw,Witten:1978bc}. If $\vev{\Phi}\neq0$, $z$ and the fermions are massive, so $e_\IR\neq0$. Nothing confines the hedgehogs and $U(1)^{(1)}_m$ is completely broken. If instead $\vev{\Phi}=0$, the massless fermions screen the photon and $U(1)^{(1)}_m$ is again unbroken. The infrared is axion--Maxwell theory with $\vartheta=\arg\Phi$, $q=2$ and $\ell=N_fQ^2$, in agreement with \cref{thm:top,thm:current}.

\section{Outlook}
\label{sec:outlook}

In this paper we have studied constraints on spontaneous symmetry breaking in theories with a class of non-invertible symmetries that we dubbed tether symmetries, characterized by a non-invertible defect $D$ that attaches the operator $V$ of an invertible symmetry $G$ to a genuine operator $T$. Roughly, the result is that if the invertible symmetry is spontaneously broken, so is the non-invertible symmetry built on it. In gapped vacua this follows from a single Ward identity, \cref{eq:ward}. In gapless vacua this argument is not available, but the conclusion still holds for ABJ-like symmetries in four dimensions. That is, if the magnetic one-form symmetry is completely broken, so is every non-invertible $D_u$ (\cref{thm:top}), and the photon is accompanied by an axion whose coupling to it is quantized in terms of the anomaly (\cref{thm:current}).

These constraints are reminiscent of 't~Hooft anomaly matching~\cite{tHooft:1979rat}, and the two are closely related. An anomaly has to be reproduced at every scale, and so does the way in which $D$ attaches $V$ to $T$, which is part of the symmetry. In the cases that we have studied this is not possible if $G$ is spontaneously broken and $D$ is not, i.e. matching the symmetry structure requires both to be broken. Sometimes the relation is explicit. For a weakly coupled photon, \cref{thm:current} is the outcome of anomaly matching before the photon is made dynamical, and in gapped vacua we recover obstructions that are regarded as anomalies of the non-invertible symmetry~\cite{Chang:2018iay,Choi:2021kmx,Apte:2022xtu,Kaidi:2023maf}. It would be interesting to make this relation precise, perhaps using that the $D_u$, like many other non-invertible symmetries~\cite{Kaidi:2021xfk}, become invertible symmetries with a mixed anomaly after gauging a discrete subgroup of $G$.

We have illustrated our results in examples, but we have not explored their implications. One direction to which we may return is that of approximate symmetries. Dynamical magnetic monopoles, however heavy, break both $U(1)^{(1)}_m$ and the $D_u$ explicitly~\cite{Cordova:2022ieu}, as in the Seiberg--Witten example of \cref{sec:examples}, and the two Goldstone bosons are affected differently. The photon remains massless, because a spontaneously broken one-form symmetry that is explicitly broken at short distances becomes exact at long distances~\cite{Cherman:2023xok}. The axion acquires a mass, because loops of monopoles generate a potential for it, which is exponentially small at weak coupling~\cite{Fan:2021ntg,Cordova:2022ieu}, unless supersymmetry forbids it as in that example. This effect is well understood, and the new element in our results is the existence of the axion. Below the mass of the monopoles, a free photon with non-zero coupling should be accompanied by a scalar that is parametrically lighter than the monopoles. It would be interesting to prove a version of \cref{thm:current} for approximate symmetries, and to express the mass of the axion in terms of the explicit breaking of the magnetic symmetry.

Another direction is phenomenology, where the explicit breaking of non-invertible chiral symmetries by dynamical monopoles is known to produce technically natural exponential hierarchies~\cite{Cordova:2022ieu}, with applications to neutrino masses~\cite{Cordova:2022fhg} and to the strong CP problem~\cite{Cordova:2024ypu}. It would be interesting to explore the phenomenological implications of our results along these lines.

Finally, it would be interesting to look for similar constraints for other symmetries and in other dimensions. In gapless vacua we have only considered ABJ-like symmetries in four dimensions, and the conclusion of \cref{st:G-broken} does not extend to every tether symmetry. For instance, free Maxwell theory at a self-dual value of the coupling is a conformal field theory with a single vacuum, so its duality defect~\cite{Choi:2021kmx,Niro:2022ctq} is not spontaneously broken~\cite{Apte:2022xtu}, although its one-form symmetries are. The proof of \cref{thm:top} uses that $D_u$ leaves the current $j_m$ invariant, which is not true of a duality defect. ABJ-like symmetries also exist in other dimensions and for symmetries of other degrees~\cite{Damia:2022bcd,Choi:2022fgx,Yokokura:2022alv}. Discrete higher groups~\cite{Benini:2018reh} are another natural setting, in which only arguments with topological operators, as in \cref{subsec:top-ops}, are available.

	
\acknowledgments

We thank Francesco Benini and Diego Delmastro for related discussions. E.G.-V. was at SISSA for part of this work, supported by MIUR PRIN Grant 2020KR4KN2 ``String Theory as a bridge between Gauge Theories and Quantum Gravity'' and by INFN Iniziativa Specifica ST\&FI. K.T. is supported by the Slovenian Research Agency (research core funding No. P1-0035). We acknowledge the use of several publicly available AI models from Anthropic and OpenAI, and support from Anthropic through the Claude Team plan for scientists.	
	
\appendix

\section{Another proof of Theorem~4.2: flux sectors on \texorpdfstring{$S^2\times S^2$}{S2xS2}}
\label{app:flux}

In this appendix we prove \cref{thm:top} in a different way, using partition functions on
$X=S^2\times S^2$ instead of the action of $D_{p/N}$ on 't~Hooft lines. We write $u=p/N$ with $\gcd(p,N)=1$, so that $D_u$ is non-invertible for $N>1$, and $U(1)^{(1)}_m$ is broken to $\ZZ_k$ as in \cref{def:Zk}. The input is the Ward identity of
$D_{p/N}$ on closed four-manifolds derived in \cite{Copetti:2023mcq}. We resolve it into magnetic flux sectors. The
idea is simple. An unbroken $D_{p/N}$ forces every flux sector with instanton number $\nu\not\equiv0\bmod N$ to have
exactly vanishing weight. A free photon, by contrast, gives a non-zero weight to every flux sector it can reach, namely
those with fluxes in $k\Z$. The two statements are compatible only if $N\mid pk^2$.

 Let $X_\lambda=S^2_1\times S^2_2$ with round metrics of areas $\lambda^2A_1$ and
$\lambda^2A_2$, and set $r=A_2/A_1$, where the limit $\lambda\to\infty$ probes the infrared. The magnetic fluxes through the
two spheres are integers $n$ and $m$. They label the flux classes
$c=n\,\omega_1+m\,\omega_2\in H^2(X,\Z)\simeq\Z^2$, where $\omega_i$ is the class with unit flux through $S^2_i$ and none
through the other sphere. The instanton number of the class $c$ is $\nu(c)=\frac12\int_Xc\cup c=nm$.

To pick out a flux sector we insert the magnetic symmetry surfaces,
\begin{equation}\label{eq:app-W}
W_\beta(\Sigma)=\exp\Big(i\beta\oint_\Sigma\star j_m^{(2)}\Big)\,.
\end{equation}
In the notation of \cref{eq:abj-attach}, $W_\beta=V_{\beta/2\pi}$.
The magnetic charges $Q_i=\oint_{S^2_i}\star j_m^{(2)}$ commute and have integer spectrum. Writing $P_{n,m}$ for the
projector onto $Q_1=n$, $Q_2=m$, the spectral decomposition gives
\begin{equation}
W_{\beta_1}(S^2_1)\,W_{\beta_2}(S^2_2)=\sum_{(n,m)\in\Z^2}e^{i(\beta_1n+\beta_2m)}\,P_{n,m}.
\end{equation}
Hence, for any local insertion $\cO$,
\begin{equation}\label{eq:app-sectors}
\big\langle\cO\;W_{\beta_1}(S^2_1)\,W_{\beta_2}(S^2_2)\big\rangle_{X_\lambda}
=\sum_{(n,m)\in\Z^2}e^{i(\beta_1n+\beta_2m)}\,Z_\lambda[\cO](n,m),
\end{equation}
where $Z_\lambda[\cO](n,m)=\langle\cO\,P_{n,m}\rangle_{X_\lambda}$.
We call $Z_\lambda[\cO](n,m)$ the weight of the flux sector $(n,m)$. It can be extracted from the correlator by a Fourier transform in $\beta$: $\beta$ is the variable conjugate to the flux. 
This uses only the integer spectrum of the magnetic charges, not a Lagrangian. In a gauge theory, inserting $P_{n,m}$ restricts the path integral to the bundle with fluxes $(n,m)$, so $Z_\lambda[\cO](n,m)$ is the path integral over that bundle with $\cO$ inserted. Resolving the flux completely, rather than only modulo $N$, is essential.\footnote{Without the surfaces $W_\beta$, \cref{eq:app-WI} constrains only the total partition function, and a decoupled Maxwell theory can satisfy this at special couplings, for example at a fixed point of S-duality combined with $\tau\to\tau-p/N$, as for the duality defect of free Maxwell theory discussed in \cref{sec:outlook}. Resolving the flux only modulo $N$ is not enough either: for $N=2$ and $\theta=\pi/2$, the sectors with $n$ and $m$ odd cancel in pairs, since $(n,m)$ and $(-n,m)$ contribute $i^{nm}+i^{-nm}=0$.}

If $\CFTIR$ has several vacua $v$, it contains the projectors $\pi_v$ onto them. These are
topological local operators with
\begin{equation}
\pi_v\pi_w=\delta_{vw}\,\pi_v,\qquad\sum_v\pi_v=\one,\qquad\langle\pi_w\rangle_v=\delta_{vw},
\end{equation}
and in a unitary CFT they span the operators of dimension zero. Inserting $\pi_v$ into a correlator on a closed
manifold keeps only the contribution of the vacuum $v$. The chiral rotation implemented by $D_{p/N}$ on local
operators permutes the projectors, $\pi_v\mapsto\pi_{D(v)}$, and $D_{p/N}$ is unbroken if it fixes every vacuum,
i.e.\ if every $\pi_v$ is chirally neutral. Restricting to a single vacuum is essential: if $D_{p/N}$ permutes the
vacua, its Ward identity can hold for the sum over vacua through cancellations between them. Since the Ward identity
below holds in the full theory, we use for $\pi_v$ a chirally neutral local operator of the full theory that flows to
it.\footnote{Take any operator that flows to $\pi_v$ and keep its chirally neutral part. If $D_{p/N}$ is unbroken,
$\pi_v$ is neutral, so the infrared limit is unchanged.} For a unique vacuum, $\pi_v=\one$.

We now derive the constraint that $D_{p/N}$ imposes on the flux-sector weights.
The Ward identity of $D_{p/N}$ on a closed four-manifold $X$ is derived in \cite{Copetti:2023mcq} by nucleating a
small bubble of $D_{p/N}$ and moving it through $X$. When $X$ has non-trivial 2-cycles, the bubble cannot simply be
shrunk away again. Instead it is brought back to touch itself and reconnected, using the fusion
$D_{p/N}\times\bar D_{p/N}$, which is not the identity but the condensation defect of $\Z_N\subset U(1)^{(1)}_m$.
This condensate produces a sum over $\Z_N$ magnetic backgrounds $b\in H^2(X,\Z_N)$, and unlinking the lines of
$\mathcal A^{N,p}$ created in the process produces a Pontryagin-square phase. The result is that the theory on $X$
equals its own $\Z_N$ gauging with discrete torsion. For chirally neutral insertions, \cite{Copetti:2023mcq}
(eq.~(4.2)),
\begin{equation}\label{eq:app-WI}
\begin{split}
\langle\cO\rangle_X=\frac{1}{\sqrt{|H^2(X,\Z_N)|}}\sum_{b\in H^2(X,\Z_N)}
&\exp\Big(\frac{2\pi i\,(p^{-1})_{\gcd(N,2)N}}{2N}\int_X\mathfrak P(b)\Big)\\
&\times\Big\langle\cO\,\exp\Big(\frac{2\pi i}{N}\int_Xb\cup\star j_m^{(2)}\Big)\Big\rangle_X,
\end{split}
\end{equation}
where $\mathfrak P$ is the Pontryagin square and $(p^{-1})_n$ is the inverse of $p$ modulo $n$. The last factor
inserts the symmetry surface $W_{2\pi/N}$ on the cycle Poincar\'e dual to $b$. The identity is proven for
$S^2\times S^2$ and, more generally, for manifolds built from 2-handles \cite{Copetti:2023mcq}.

\begin{lemma}\label{lem:app-WI}
For every chirally neutral local operator $\cO$, every $\lambda$ and every flux sector $(n,m)$,
\begin{equation}\label{eq:app-sectorWI}
\Big(1-e^{-\frac{2\pi ip}{N}nm}\Big)\,Z_\lambda[\cO](n,m)=0 .
\end{equation}
\end{lemma}

\begin{proof}
First, we show that \eqref{eq:app-WI} still holds when the surfaces
$W_{\beta_1}(S^2_1)$ and $W_{\beta_2}(S^2_2)$ are inserted on both sides, for all $\beta_i\notin\frac{2\pi}{N}\Z$.
(The excluded values do not affect the Fourier coefficients below. For $\beta_1,\beta_2\in\frac{2\pi}{N}\Z$ the
surfaces form a $\Z_N$ background, and the identity in its presence is eq.~(4.14) of \cite{Copetti:2023mcq}.) A
surface $W_\beta$ could end on $D_{p/N}$ only along a line of $\mathcal A^{N,p}$ of charge $N\beta/2\pi$. For
$\beta\notin\frac{2\pi}{N}\Z$ this is not an integer, so the surface can only cross the defect. It carries no magnetic
charge, so, unlike an 't~Hooft line, it does not get a surface attached. It braids trivially with the lines of
$\mathcal A^{N,p}$, which carry fractional electric charge, and with the $\Z_N$ magnetic surfaces of the condensate.
Finally, the chiral rotation leaves $F$, and hence $W_\beta$, invariant. So the surfaces are spectators throughout the
derivation of \eqref{eq:app-WI}.\footnote{In a
Lagrangian theory the statement is immediate for all $\beta$: the rotation acts only on the matter fields and on
$\theta$, while $W_\beta=e^{i\beta\oint F/2\pi}$ depends only on $F$.}

Next, we evaluate the sum over $b$. Write $b=b_1\omega_1+b_2\omega_2$ with $b_i\in\Z_N$, so that
$|H^2(X,\Z_N)|=N^2$. Since $\omega_1$ is Poincar\'e dual to $S^2_2$ and $\omega_2$ to $S^2_1$, the background
insertion in \eqref{eq:app-WI} consists of the surfaces $W_{2\pi b_2/N}(S^2_1)$ and $W_{2\pi b_1/N}(S^2_2)$. It shifts
the angles, $\beta_1\to\beta_1+2\pi b_2/N$ and $\beta_2\to\beta_2+2\pi b_1/N$, so by \eqref{eq:app-sectors} it
multiplies the weight of the sector $(n,m)$ by $e^{\frac{2\pi i}{N}(b_2n+b_1m)}$. For the twist, lift $b$ to an
integral class, which is possible since $H^2(X,\Z)$ has no torsion. Then
$\int\mathfrak P(b)=\int(b_1\omega_1+b_2\omega_2)^2=2b_1b_2$ mod $2N$, and the twist becomes $e^{\frac{2\pi i}{N}p^{-1}b_1b_2}$.
The sum over $b_2$ is a sum of roots of unity and forces $b_1\equiv-pn$:
\begin{equation}
\sum_{b_1,b_2\in\Z_N}e^{\frac{2\pi i}{N}\left(p^{-1}b_1b_2+b_1m+b_2n\right)}
=N\,e^{-\frac{2\pi ip}{N}nm}.
\end{equation}
The factor $N$ cancels the prefactor $1/\sqrt{|H^2(X,\Z_N)|}=1/N$. Hence the right-hand side of \eqref{eq:app-WI},
with the surfaces inserted, is
\begin{equation}
\sum_{(n,m)\in\Z^2}e^{i(\beta_1n+\beta_2m)}\,e^{-\frac{2\pi ip}{N}nm}\,Z_\lambda[\cO](n,m).
\end{equation}
This is the effect of $\theta\to\theta-2\pi p/N$ on the sector of instanton number $nm$.

Finally, the left-hand side is \eqref{eq:app-sectors}. Subtracting, we find
\begin{equation}
\sum_{(n,m)\in\Z^2}e^{i(\beta_1n+\beta_2m)}\big(1-e^{-2\pi ipnm/N}\big)\,Z_\lambda[\cO](n,m)=0
\end{equation}
for all $\beta_i\notin\frac{2\pi}{N}\Z$.
Multiplying by $e^{-i(\beta_1n+\beta_2m)}$ and integrating over $\beta$ picks out a single term, which gives
\eqref{eq:app-sectorWI}.\footnote{The argument does not depend on the overall normalization of \eqref{eq:app-WI}. With
an arbitrary constant $C$ in front, one finds $(1-Ce^{-2\pi ipnm/N})Z_\lambda[\cO](n,m)=0$, and any sector with
$nm=0$ and non-zero weight, such as $(k,0)$ below, fixes $C=1$.}
\end{proof}

The lemma is exact and uses no dynamical input. The dynamics enters through the infrared weights, which we compute
next.

\begin{proposition}\label{prop:app-IR}
Let $U(1)^{(1)}_m$ be spontaneously broken, with $k$ as in \eqref{eq:Jm-IR}. Then for every
vacuum $v$, as $\lambda\to\infty$,
\begin{equation}\label{eq:app-IRweights}
Z_\lambda[\pi_v](kn',km')=\mathcal Z_v(\lambda)\;e^{-\frac{2\pi^2}{e_v^2}\left(n'^2r+m'^2/r\right)}
\,e^{i\theta_vn'm'}\,\big(1+o(1)\big)
\end{equation}
for all $(n',m')\in\Z^2$, while $Z_\lambda[\pi_v](n,m)=o(\mathcal Z_v)$ for $(n,m)\notin k\Z^2$. Here $0<e_v<\infty$ and
$\theta_v$ are the coupling and $\theta$-angle of the infrared photon in the vacuum $v$, and $\mathcal Z_v(\lambda)>0$ is
independent of the sector.
\end{proposition}

\begin{proof}
\textit{Decoupling in the vacuum $v$.} By step~1 of \cref{subsec:current}, in particular \cref{eq:SIR}, the large-volume theory is the free
Maxwell theory of $f$ times the matter CFT, deformed by irrelevant couplings, which are suppressed as
$\lambda\to\infty$. The only marginal couplings between the two sectors are $\cO f\wedge\star f$ and $\cO f\wedge f$ with
$\Delta(\cO)=0$.\footnote{A coupling $f\wedge\cO_2$ would require $\Delta(\cO_2)=2$, i.e.\ a second free photon, and is a
kinetic mixing that can be removed by a field redefinition.} Such $\cO$ are topological, hence linear combinations of the
projectors $\pi_u$. With $\pi_v$ inserted they become numbers, which are absorbed into the coupling $e_v$ and the angle
$\theta_v$. So in the vacuum $v$ the photon is completely decoupled, and the matter sector, which does not see the
flux, contributes a factor independent of the sector.

\textit{Which sectors survive.} The photon has integer fluxes $(n',m')$ through the two spheres. By \eqref{eq:Jm-IR},
and since $\oint dY^{(1)}=0$ on closed surfaces, these carry magnetic charges $Q_1=kn'$ and $Q_2=km'$. A sector with
$(n,m)\notin k\Z^2$ has no counterpart in the infrared theory: its flux must be carried by gapped degrees of freedom,
such as a flux tube, at a cost that grows with $\lambda$. Since the deep infrared is a conformal field theory deformed by irrelevant operators, as assumed in \cref{sec:gapless}, its weight is therefore negligible
compared to $\mathcal Z_v$ at large volume.

\textit{The weights.} In the photon sector $(n',m')$ write $f=2\pi(n'\omega_1+m'\omega_2)+da$, with $\omega_i$ the
harmonic representatives (normalized area forms). The cross terms with $da$ vanish, and the fluctuations $a$ give a
determinant independent of $(n',m')$. Using $\star\omega_1=r\,\omega_2$ and $\star\omega_2=r^{-1}\omega_1$, the action
$\frac{1}{2e_v^2}\int f\wedge\star f$ evaluates to $\frac{2\pi^2}{e_v^2}(n'^2r+m'^2/r)$, and the $\theta$-term
$\frac{\theta_v}{8\pi^2}\int f\wedge f$ to $\theta_vn'm'$. Since Maxwell theory is scale invariant, these do not depend on
$\lambda$. All sector-independent factors are collected in $\mathcal Z_v$. It is the partition function on $X_\lambda$ of a
unitary theory, the matter CFT in the vacuum $v$ times the photon fluctuations, and hence positive by reflection
positivity.
\end{proof}

Combining the two results gives the theorem.

\begin{theorem}\label{thm:app}
Let $U(1)^{(1)}_m$ be spontaneously broken with $k$ as in \eqref{eq:Jm-IR}. Then every
$D_{p/N}$ with $N\nmid pk^2$ is spontaneously broken. In particular, if $U(1)^{(1)}_m$ is completely broken ($k=1$),
every non-invertible $D_{p/N}$ is broken.
\end{theorem}

\begin{proof}
Suppose $D_{p/N}$ is unbroken and pick a vacuum $v$. Then $\pi_v$ is chirally neutral, so Lemma~\ref{lem:app-WI}
applies to $\cO=\pi_v$. Take the sector $(k,k)$, the smallest surviving sector with non-zero instanton number $k^2$.
For every $\lambda$,
\begin{equation}
\big(1-e^{-2\pi ipk^2/N}\big)\,Z_\lambda[\pi_v](k,k)=0.
\end{equation}
By Proposition~\ref{prop:app-IR}, $Z_\lambda[\pi_v](k,k)=\mathcal Z_v\,e^{-\frac{2\pi^2}{e_v^2}(r+1/r)}e^{i\theta_v}
\big(1+o(1)\big)$, which is non-zero for large $\lambda$, since $\mathcal Z_v>0$ and $e_v<\infty$. Hence
$e^{2\pi ipk^2/N}=1$, i.e.\ $N\mid pk^2$, a contradiction.
\end{proof}

This reproduces \cref{thm:top}, and it is the strongest constraint that the Ward identity on $S^2\times S^2$ can give: if $N\mid pk^2$, every surviving sector has $pnm\in N\Z$, so \cref{eq:app-sectorWI} gives no constraint. The current-algebra argument of \cref{subsec:current} is stronger: in the example of \cref{sec:examples} with $k=2$, $D_{1/4}$ and $D_{3/4}$ are allowed here but broken by \cref{thm:current}.

\bibliographystyle{JHEP}
\bibliography{SymHol}
	
\end{document}